\pdfoutput=1
\PassOptionsToPackage{table}{xcolor}
\documentclass[conference,compsoc]{IEEEtran}

\usepackage{cite}

\usepackage{nicefrac}
\usepackage{siunitx}
\usepackage{array}
\usepackage{framed}
\usepackage{booktabs}
\usepackage{amsmath}
\usepackage{amssymb}
\usepackage{amsthm}
\usepackage{tabularx}
\usepackage{float}
\usepackage{placeins}
\usepackage{wrapfig}
\usepackage{graphicx}
\usepackage{textcomp}
\usepackage{latexsym}
\usepackage{enumerate}
\usepackage{algorithm2e}
\RestyleAlgo{ruled}
\SetAlgoCaptionSeparator{ }
\SetAlCapSty{textbf}
\SetAlCapFnt{}
\SetAlCapNameSty{textnormal}
\SetAlCapNameFnt{\normalfont}
\SetNlSty{textnormal}{}{:}
\DontPrintSemicolon
\usepackage{xparse}
\usepackage{xspace}
\usepackage{multirow}
\usepackage{multicol}
\usepackage{makecell}
\usepackage{pifont}
\usepackage{csvsimple}
\usepackage{comment}
\usepackage{enumitem}
\usepackage{mathtools}
\usepackage{tikz}
\usepackage{pgfplots}
\usepackage{pgfplotstable}
\usepackage{url}

\ifCLASSOPTIONcompsoc
  \usepackage[caption=false,font=footnotesize,labelfont=rm,textfont=rm]{subfig}
\else
  \usepackage[caption=false,font=footnotesize]{subfig}
\fi

\usepackage[hidelinks]{hyperref}

\AtBeginDocument{%
  \setlength{\abovedisplayskip}{1ex plus 2pt minus 1pt}%
  \setlength{\belowdisplayskip}{\abovedisplayskip}%
  \setlength{\abovedisplayshortskip}{0pt plus 2pt}%
  \setlength{\belowdisplayshortskip}{\belowdisplayskip}%
}

\makeatletter
\renewcommand{\section}{%
  \@startsection{section}{1}{\z@}%
  {7pt}%
  {6pt plus 1pt minus 1pt}%
  {\normalfont\large\bfseries}}
\renewcommand{\subsection}{%
  \@startsection{subsection}{2}{\z@}%
  {7pt}%
  {6pt plus 1pt minus 1pt}%
  {\normalfont\sublargesize\bfseries}}
\makeatother

\usetikzlibrary{
  shapes,
  shapes.geometric,
  arrows,
  positioning,
  calc,
  fit,
  backgrounds,
  pgfplots.groupplots,
  matrix
}

\pgfplotsset{compat=1.9}

\DeclareMathAlphabet{\mathcal}{OMS}{cmsy}{m}{n}

\DeclareGraphicsExtensions{%
    .png,.PNG,%
    .pdf,.PDF,%
    .jpg,.mps,.jpeg,.jbig2,.jb2,.JPG,.JPEG,.JBIG2,.JB2}

\theoremstyle{definition}
\newtheorem{definition}{Definition}
\theoremstyle{plain}
\newtheorem{theorem}{Theorem}
\newtheorem{lemma}{Lemma}
\newtheorem{proposition}{Proposition}
\newtheorem{corollary}{Corollary}

\usepackage{xparse}
\newcommand{\bnm}{\begin{newmath}}
\newcommand{\enm}{\end{newmath}}

\newcommand{\bea}{\begin{eqnarray*}}%
\newcommand{\eea}{\end{eqnarray*}}%

\newcommand{\bne}{\begin{newequation}}
\newcommand{\ene}{\end{newequation}}

\newcommand{\bal}{\begin{newalign}}
\newcommand{\eal}{\end{newalign}}

\newenvironment{newalign}{\begin{align}%
\setlength{\abovedisplayskip}{4pt}%
\setlength{\belowdisplayskip}{4pt}%
\setlength{\abovedisplayshortskip}{6pt}%
\setlength{\belowdisplayshortskip}{6pt} }{\end{align}}

\newenvironment{newmath}{\begin{displaymath}%
\setlength{\abovedisplayskip}{4pt}%
\setlength{\belowdisplayskip}{4pt}%
\setlength{\abovedisplayshortskip}{6pt}%
\setlength{\belowdisplayshortskip}{6pt} }{\end{displaymath}}

\newenvironment{newequation}{\begin{equation}%
\setlength{\abovedisplayskip}{4pt}%
\setlength{\belowdisplayskip}{4pt}%
\setlength{\abovedisplayshortskip}{6pt}%
\setlength{\belowdisplayshortskip}{6pt} }{\end{equation}}

\newcounter{ctr}

\newcounter{mytable}
\def\mytable{\begin{centering}\refstepcounter{mytable}}
\def\endmytable{\end{centering}}

\newcounter{myfig}
\def\myfig{\begin{centering}\refstepcounter{myfig}}
\def\endmyfig{\end{centering}}

\newlength{\saveparindent}
\newlength{\saveparskip}
\newcommand{\E}{{\rm I\kern-.3em E}}

\renewcommand{\eqref}[1]{\mbox{Equation~(\ref{#1})}}

\def \part {part}

\newtheorem{remark}{Remark}

\def \blackslug{\hbox{\hskip 1pt \vrule width 4pt height 8pt
    depth 1.5pt \hskip 1pt}}
\def \qed{\quad\blackslug\lower 8.5pt\null\par}

\newcounter{mynote}[section]

\newcommand\ignore[1]{}

\DeclareMathSymbol{\mlq}{\mathord}{operators}{``}
\DeclareMathSymbol{\mrq}{\mathord}{operators}{`'}

\newcommand{\rhf}[2]{R_{f, \gamma}}

\DeclareDocumentCommand{\edist}{o o}{
  \ensuremath{
    \IfNoValueTF{#1}{{d}}{{\sf d}(#1,#2)}
  }
}

\newcommand{\olrk}[1]{\ifx\nursymbol#1\else\!\!\mskip4.5mu plus 0.5mu\left(\mskip0.5mu plus0.5mu #1\mskip1.5mu plus0.5mu \right)\fi}

\NewDocumentCommand{\indseq}{ O{1} O{r} }{{#1}\ldots {#2}}

\usepackage{acronym}
\usepackage{xspace}
\usepackage{xcolor}

\newcommand{\eat}[1]{}

\acrodef{iot}[IoT]{Internet of Things}

\newcommand{\tool}{{RADAR}\xspace}
\acrodef{sgd}[FedSGD]{Federated Stochastic Gradient Descent}

\acrodef{avg}[FedAvg]{Federated Averaging}

\definecolor{dkgreen}{rgb}{0,0.6,0}

\SetCommentSty{mycommfont}

\newcommand{\Oone}{%
	\tikz[baseline=-0.6ex]{
		\node[circle, fill=black, text=white, minimum size=1.1em, inner sep=0pt, font=\scriptsize\bfseries] {O1};
	}%
}

\newcommand{\Otwo}{%
	\tikz[baseline=-0.6ex]{
		\node[circle, fill=black, text=white, minimum size=1.1em, inner sep=0pt, font=\scriptsize\bfseries] {O2};
	}%
}

\newcommand{\Othree}{%
	\tikz[baseline=-0.6ex]{
		\node[circle, fill=black, text=white, minimum size=1.1em, inner sep=0pt, font=\scriptsize\bfseries] {O3};
	}%
}

\newcommand{\cmark}{\ding{51}}
\newcommand{\xmark}{\ding{55}}

\def\thetitle{\tool: Bounded-Leakage Robust Aggregation for Federated Learning via Post-Submission Projection Sampling}

\title{\thetitle}

\author{%
\IEEEauthorblockN{%
Jiaping Gui\textsuperscript{*},
Yezhan Pang,
Jingwen Leng,
Cunqing Hua, and
Yue Wu%
}%
\IEEEauthorblockA{%
Shanghai Jiao Tong University\\
\{jgui, pangyezh, cqhua, wuyue\}@sjtu.edu.cn,\quad leng-jw@cs.sjtu.edu.cn\\
\textsuperscript{*}Corresponding author.%
}%
}

\begin{document}

\maketitle

\begin{abstract}
	
	Federated learning faces a tension among client-update confidentiality, Byzantine robustness, and per-round efficiency: cryptographic aggregation conceals the signal that robust filtering requires, while robust rules that inspect plaintext updates forgo confidentiality. We present \tool, a role-separated framework that keeps updates masked while exposing limited structure for filtering. Clients apply PRF-based additive masking under keys held by a non-colluding Key Center, a Shuffler removes identities, and an Aggregation Server recovers only low-dimensional locality-sensitive hashing projections by subtracting projected mask terms, from which it constructs a pairwise distance proxy. iDBHC, an adaptive density-based clustering algorithm, retains multiple density-consistent clusters, including benign minority ones, and Cluster-based Robust Aggregation scores each retained centroid against a trusted reference, down-weights low-trust clusters, and clips them before the final sum. The projection seed is sampled only after submissions are fixed and is never disclosed to clients, which prevents null-space evasion. We prove that, under PRF assumptions and pairwise non-collusion among the three roles, the server learns nothing beyond what the protocol deliberately releases; trusted-reference clipping in turn bounds the aggregate for any retained partition, with stronger suppression and convergence under a reference-controlled error budget. On MNIST and CIFAR-10 against five poisoning attacks, \tool is highest or tied-highest in 63 of 80 settings, reaches $78.62\%$ under $20\%$ Min-Max on Non-IID CIFAR-10 versus $46.97\%$ (ESFL), and retains $73.82\%$ under a coordinated white-box attack versus $62.84\%$ (ESFL); per-client upload is about $80\times$ lower than ESFL.

\end{abstract}

\section{Introduction}
\label{sec:intro}

Federated Learning (FL) enables multiple clients to collaboratively train a global model without exposing raw local data, aligning with modern data protection regulations. However, the distributed nature of FL introduces security and privacy vulnerabilities that remain unresolved.

Robust aggregation rules~\cite{blanchard_machine_2017,yin_byzantine-robust_2018,xu_byzantine-robust_2022,pillutla_robust_2022,cao_fltrust_2021} can filter Byzantine attacks, but many require direct access to individual client updates or their statistics, creating tension with client-update confidentiality. Conversely, primitives such as homomorphic encryption (HE)~\cite{liu_privacy-enhanced_2021,ma_shieldfl_2022} and functional encryption (FE)~\cite{zeng_esfl_2025} can better protect client-update values, but nonlinear robust filtering over protected updates is substantially more expensive. Existing systems therefore face a difficult trade-off among client-update confidentiality, Byzantine robustness, and efficiency. Compounding this tension, under Non-IID data distributions, benign updates naturally form multiple clusters, while stealthy attacks can remain within benign distance while steering the global model~\cite{baruch_little_2019,shejwalkar_manipulating_2021}.

We observe that no existing design point simultaneously satisfies all three requirements. First, schemes that seek strong client-update confidentiality while supporting Byzantine-robust filtering rely on additional cryptographic mechanisms such as HE, FE, or secure computation~\cite{ma_shieldfl_2022,zeng_esfl_2025,hou_priroagg_2025}, yet the distance and similarity operations used by robust aggregation are expensive to evaluate over protected high-dimensional updates. Second, clustering-based defenses such as FLAME~\cite{nguyen_flame_nodate} retain a single majority cluster and exclude the remaining updates. Under highly Non-IID data, this can discard useful minority distributions and misclassify benign outliers as malicious. Third, many protocols score each client's update individually~\cite{cao_fltrust_2021}, so the final-stage workload grows linearly with the client count. These limitations compound: cryptographic overhead discourages robust detection, while per-client trust scoring creates a linear bottleneck in the final evaluation stage.

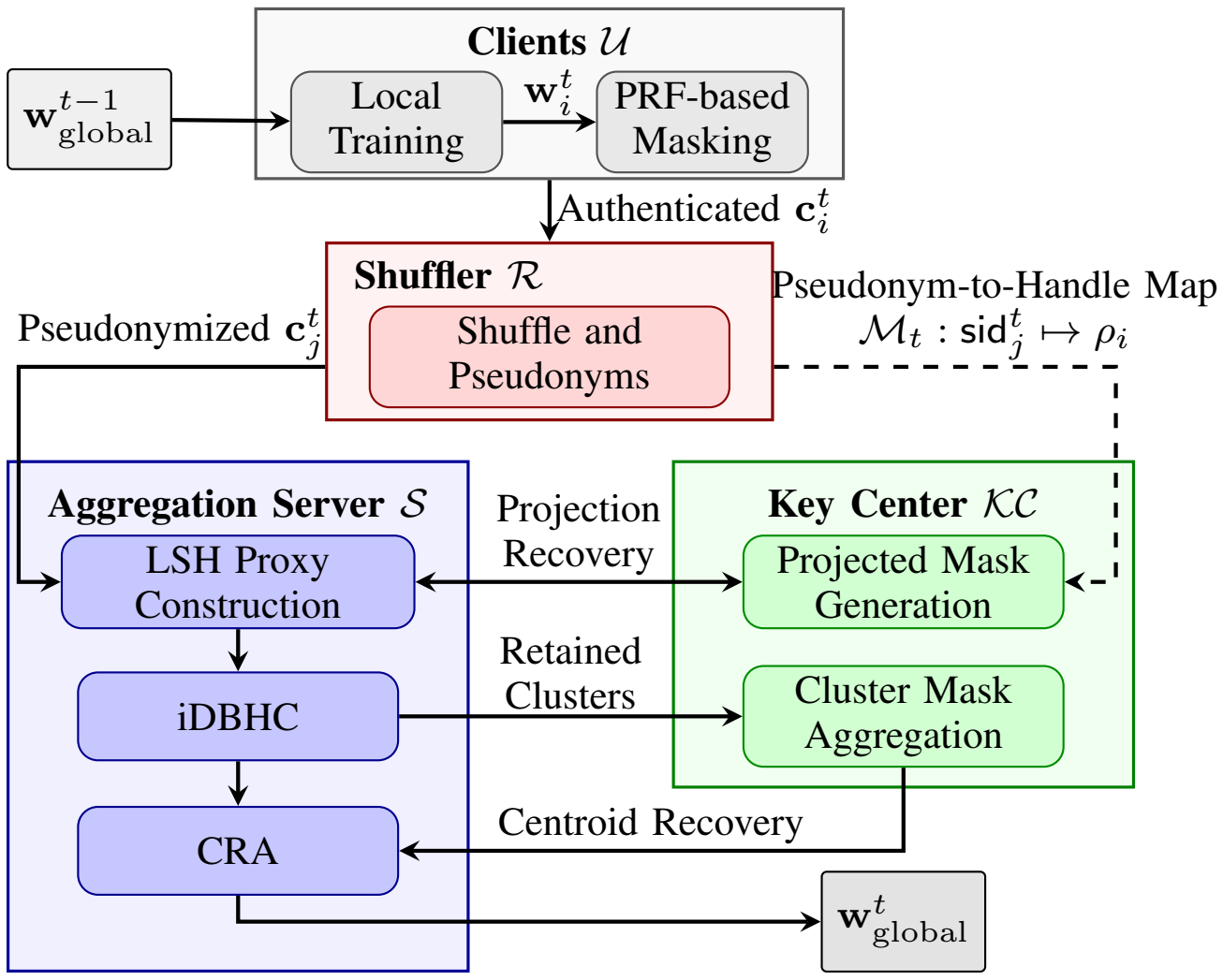
\begin{figure}[t]
  \centering
  \footnotesize
  \begin{tikzpicture}[
    >=stealth,
    clientbox/.style={
      rectangle,
      fill=gray!5,
      draw=gray!70!black,
      line width=0.6pt,
      minimum width=4.15cm,
      minimum height=1.20cm
    },
    shufflerbox/.style={
      rectangle,
      fill=red!5,
      draw=red!55!black,
      line width=0.6pt,
      minimum width=3.15cm,
      minimum height=1.25cm
    },
    serverbox/.style={
      rectangle,
      fill=blue!6,
      draw=blue!60!black,
      line width=0.6pt,
      minimum width=3.25cm,
      minimum height=4.40cm
    },
    kcbox/.style={
      rectangle,
      fill=green!6,
      draw=green!50!black,
      line width=0.6pt,
      minimum width=3.25cm,
      minimum height=4.40cm
    },
    servermodule/.style={
      rectangle,
      rounded corners=4pt,
      fill=blue!22,
      draw=blue!55!black,
      align=center,
      text width=2.12cm,
      minimum height=2.2em,
      inner sep=2pt,
      font=\footnotesize
    },
    kcmodule/.style={
      rectangle,
      rounded corners=4pt,
      fill=green!18,
      draw=green!55!black,
      align=center,
      text width=2.12cm,
      minimum height=2.2em,
      inner sep=2pt,
      font=\footnotesize
    },
    clientmodule/.style={
      rectangle,
      rounded corners=4pt,
      fill=gray!18,
      draw=gray!65!black,
      align=center,
      text width=1.35cm,
      minimum height=2.1em,
      inner sep=2pt,
      font=\footnotesize
    },
    shufflermodule/.style={
      rectangle,
      rounded corners=4pt,
      fill=red!16,
      draw=red!55!black,
      align=center,
      text width=2.40cm,
      minimum height=2.1em,
      inner sep=2pt,
      font=\footnotesize
    },
    endpoint/.style={
      rectangle,
      rounded corners=1pt,
      fill=gray!12,
      draw,
      align=center,
      minimum height=2.5em,
      inner sep=3pt,
      font=\footnotesize
    },
    cross/.style={->,black,thick},
    inner/.style={->,black,thick},
    private/.style={->,black,thick,dashed},
    msg/.style={text=black,align=center,inner sep=1pt,font=\footnotesize}
  ]
    \node[endpoint] (previous) at (-3.25,-0.18)
      {$\mathbf w_{\mathrm{global}}^{t-1}$};
    \node[clientbox] (clientbox) at (0,0) {};
    \node[font=\footnotesize\bfseries,anchor=north] at ([yshift=-1pt]clientbox.north)
      {Clients $\mathcal U$};
    \node[clientmodule] (localtrain) at (-1.08,-0.20) {Local Training};
    \node[clientmodule] (mask) at (1.08,-0.20) {PRF-based Masking};

    \node[shufflerbox] (shufflerbox) at (0,-1.68) {};
    \node[font=\footnotesize\bfseries,anchor=north west] at ([xshift=3pt,yshift=-1pt]shufflerbox.north west)
      {Shuffler $\mathcal R$};
    \node[shufflermodule] (shuffler) at (0,-1.86) {Shuffle and Pseudonyms};

    \node[serverbox,minimum height=3.60cm] (serverbox) at (-2.20,-4.40) {};
    \node[kcbox,minimum height=2.30cm] (kcbox) at (2.50,-3.75) {};
    \node[font=\footnotesize\bfseries,anchor=north] at ([yshift=-3pt]serverbox.north)
      {Aggregation Server $\mathcal S$};
    \node[font=\footnotesize\bfseries,anchor=north] at ([yshift=-3pt]kcbox.north)
      {Key Center $\mathcal{KC}$};

    \node[servermodule,text width=2.35cm] (proxy) at (-2.20,-3.45)
      {LSH Proxy\\Construction};
    \node[servermodule] (idbhc) at (-2.20,-4.40) {iDBHC};
    \node[servermodule] (centroid) at (-2.20,-5.35) {CRA};

    \node[kcmodule] (maskproj) at (2.50,-3.45) {Projected Mask\\Generation};
    \node[kcmodule] (maskagg) at (2.50,-4.40) {Cluster Mask\\Aggregation};

    \node[endpoint,fill=gray!22,anchor=south] (global)
      at (kcbox.center |- serverbox.south)
      {$\mathbf w_{\mathrm{global}}^t$};

    \draw[cross] (previous) -- (localtrain);
    \draw[inner] (localtrain) -- node[msg,above]
      {$\mathbf w_i^t$} (mask);
    \draw[cross] (clientbox.south) -- node[msg,right]
      {Authenticated $\mathbf c_i^t$} (shufflerbox.north);
    \draw[cross] ([yshift=-0.25cm]shufflerbox.west) -- node[msg,above]
      {Pseudonymized $\mathbf c_j^t$} (-3.75,-1.93) |- (proxy.west);
    \draw[private] ([yshift=-0.25cm]shufflerbox.east) -- node[msg,above,xshift=10pt]
      {Pseudonym-to-Handle Map\\$\mathcal M_t:\mathsf{sid}_j^t\mapsto\rho_i$}
      (4.00,-1.93) |- (maskproj.east);

    \draw[<->,black,thick] (proxy.east) -- node[msg,above]
      {Projection\\Recovery} (maskproj.west);
    \draw[inner] (proxy) -- (idbhc);
    \draw[cross] (idbhc.east) -- node[msg,above]
      {Retained\\Clusters} (maskagg.west);
    \draw[inner] (idbhc) -- (centroid);
    \draw[cross] (maskagg.south) |- node[msg,above,pos=0.75]
      {Centroid Recovery} (centroid.east);
    \draw[cross] (centroid.south) |- (global.west);
  \end{tikzpicture}
  \caption{High-level workflow of \tool. Here, $\mathbf w$ denotes an
  update vector, $\mathbf c_i^t$ denotes the corresponding client-side
  PRF-masked update, and $\mathbf c_j^t$ denotes its pseudonymized
  shuffled record. The dashed link conveys the round-specific mapping
  $\mathcal M_t$ from pseudonyms $\mathsf{sid}_j^t$ to opaque client
  handles $\rho_i$ only to $\mathcal{KC}$ for mask regeneration.}
  \label{fig:radar_mainflow}
\end{figure}

In this paper, we propose \tool, a robust aggregation framework for FL that keeps client updates masked while still allowing the server to detect and suppress Byzantine contributions. \tool uses a three-party architecture (Figure~\ref{fig:radar_mainflow}) in which no single entity holds both a client's identity and its update: a Shuffler removes identifying information, a Key Center holds the masking keys, and an Aggregation Server processes the masked updates. The server thus obtains only a low-dimensional projection of each update, sufficient to group and score clients but not the full-dimensional update itself. \tool is designed around an explicit leakage profile: we specify what the server is allowed to learn and prove that, under standard cryptographic assumptions and the stated non-collusion model, the server learns nothing beyond this profile (Theorem~\ref{thm:privacy_under_explicit_leakage}). This bounded, analyzable leakage is what allows robust filtering to coexist with masked client updates. We realize the profile through three technical elements, each addressing a limitation above.

\noindent\textbf{Masked updates with post-submission projection sampling.}
Clients mask their updates with PRF-based additive masking under independent keys shared with the Key Center $\mathcal{KC}$. The Shuffler $\mathcal{R}$ strips identifying information before forwarding the masked batch to the Aggregation Server $\mathcal{S}$. \tool recovers only $K$-dimensional linear projections ($K\ll d$): $\mathcal{S}$ computes masked projections, $\mathcal{KC}$ returns only the corresponding projected mask terms, and subtraction yields anonymous low-dimensional projections from which \tool derives locality-sensitive hashing (LSH) signatures and a pairwise distance proxy. For each approved cluster, $\mathcal{KC}$ returns the sum of its members' masks, so $\mathcal{S}$ recovers the cluster centroid without receiving individual masks, client keys, full-dimensional plaintext updates, or the identity map.

The round's projection vectors are sampled \emph{after} the round's submissions are fixed and are never revealed to clients (Section~\ref{sec:post_submission_sampling}). A Byzantine client therefore cannot place a perturbation in the null space of the realized projection matrix, an evasion that would leave its LSH signature and proxy distances unchanged while altering the full-dimensional update that is later aggregated. Role-separated recovery, post-submission sampling, and selective unmasking of only eligible clusters together bind each released projection to the submitted ciphertext under a seed that is unpredictable at submission time.

\noindent\textbf{Similarity-based grouping followed by cluster-level trust.}
Cluster-level scoring is only as informative as the clusters it scores: a centroid that mixes benign and malicious updates receives a single score, so the scoring stage can neither fully retain its benign members nor fully suppress its malicious ones. \tool therefore divides the work between two stages (Section~\ref{sec:grouping_rationale}). iDBHC, an adaptive density-based hierarchical clustering algorithm, is responsible for grouping quality: it extracts candidate density thresholds from distance quantiles, merges clusters by medoid distance to resist boundary manipulation, and selects the cluster count by an elbow criterion, so that coordinated attacks collapse into compact clusters while benign minority clients are retained as candidates rather than discarded as outliers. Cluster-based Robust Aggregation (CRA) is responsible for trust: it scores each retained centroid against a trusted root reference by directional alignment and magnitude consistency, softly down-weights low-trust clusters through temperature-scaled weighting, and clips the centroids used in the final sum around the reference. Scoring $C$ centroids instead of $N$ client updates shifts the final trust-evaluation stage from client-level to cluster-level processing.

\noindent\textbf{Two-tier robustness and bounded leakage.}
Because every centroid is clipped to a ball around the trusted reference, the global update stays inside that ball however iDBHC partitions the clients (Theorem~\ref{thm:sketch_aggregation_robustness}). Within the ball, the weight on clusters containing attackers shrinks exponentially as their trust scores fall below those of clean clusters, and the resulting aggregation error sets the neighborhood to which training converges (Theorems~\ref{thm:sketch_aggregation_robustness} and~\ref{thm:convergence_radar}); Section~\ref{sec:robustness_boundaries} tests these conditions with white-box attacks on clustering, reference scoring, or both. For privacy, the server provably learns nothing beyond the stated leakage profile (Theorem~\ref{thm:privacy_under_explicit_leakage}), and Section~\ref{sec:privacy_views} measures how much of an update can be reconstructed from what is released.

We evaluate \tool on MNIST and CIFAR-10 under IID and Non-IID settings (Dirichlet $\alpha_{\mathrm{Dir}} = 0.8, 0.4, 0.1$) against five attacks (Label Flipping~\cite{bhagoji2019analyzing}, Gaussian Noise~\cite{blanchard_machine_2017}, ALIE~\cite{baruch_little_2019}, IPM~\cite{xie_fall_2020}, Min-Max~\cite{shejwalkar_manipulating_2021}) with malicious-client ratios from $10\%$ to $50\%$, comparing against FLTrust~\cite{cao_fltrust_2021}, PriRoAgg~\cite{hou_priroagg_2025}, ESFL~\cite{zeng_esfl_2025}, ClusterGuard~\cite{zhao_clusterguard_2026}, and HPE-LSH~\cite{jia_hpe_lsh_2026}. Under $20\%$ Min-Max on CIFAR-10 Non-IID, \tool reaches $78.62\%$ accuracy versus $46.97\%$ (ESFL) and $51.81\%$ (ClusterGuard); under a coordinated white-box attack targeting both clustering and trusted-reference scoring, it retains $73.82\%$, versus $62.84\%$, $59.32\%$, and $48.00\%$ for ESFL, ClusterGuard, and HPE-LSH. Ablation shows that LSH-based iDBHC preserves nearly the same robustness as its exact-distance variant while improving clustering efficiency, and that removing directional or magnitude scoring degrades accuracy by up to $42$ points. For overhead, at $d=10^6$ each client uploads $7.6$ MiB per round, compared with $7.8$ MiB (ClusterGuard), $76.3$ MiB (PriRoAgg), and $610.4$ MiB (ESFL); at $N=2{,}000$, the Aggregation Server's per-round pipeline takes $129.57$ seconds, $49.6\%$ less than HPE-LSH and $32.9\%$ less than ClusterGuard.

We summarize our contributions as follows.
\begin{itemize}[leftmargin=*, noitemsep, topsep=0pt]
	\item We design \tool, a role-separated framework that enables Byzantine-robust filtering over masked updates, and introduce post-submission projection sampling to prevent null-space evasion; the implementation is publicly available at \url{https://anonymous.4open.science/r/RADAR-3610/}.
	\item We propose a two-stage design that separates grouping (iDBHC) from trust assignment (CRA) so that benign minority clusters remain eligible for aggregation.
	\item We prove an unconditional clipping bound, conditional suppression and convergence, and simulation-based confidentiality relative to this leakage profile.
	\item We evaluate \tool under five poisoning attacks and coordinated white-box attacks on IID and Non-IID partitions, and show it preserves accuracy under attack while keeping per-client upload and aggregation cost low.
\end{itemize}

\section{Preliminaries}
\label{sec:preliminaries}

We present building blocks and assumptions underlying \tool. Table~\ref{tab:notation} in Appendix~\ref{sec:notation} summarizes the notation. 

\subsection{Notation and Cryptographic Interface}

Let $N$ be the number of clients, $d$ the model dimension, and $p$ the message modulus. Client $u_i$ holds an independent secret key $K_i\in\{0,1\}^{\lambda}$ and a stable opaque handle $\rho_i$; in round $t$, the Shuffler assigns it a fresh pseudonym $\mathsf{sid}_j^t$. Updates are encoded into $\mathbb{Z}_p^d$ and decoded with public fixed-point parameters. All mask operations occur in $\mathbb{Z}_p$; $\operatorname{center}_p$ selects signed representatives in $[-p/2,p/2)$ per coordinate.

\tool uses an abstract pseudorandom function (PRF) $\mathsf{PRF}:\{0,1\}^{\lambda}\times\mathcal{X}\to\mathbb{Z}_p^d$ whose output is interpreted as a $d$-coordinate mask. For a uniformly sampled key, oracle access to $\mathsf{PRF}(K,\cdot)$ is computationally indistinguishable from access to a random function that assigns independent uniform vectors to distinct contexts and repeats its output on repeated queries. Each client's context $x_i^t=\operatorname{EncodeCtx}(\tau_t,\rho_i)$ binds its handle to a public tag $\tau_t$ containing the protocol identifier, a unique session identifier, the round, and $(d,p)$. Distinct submissions use distinct contexts under the same key, so re-evaluation reproduces the same mask for projection recovery and aggregation. We instantiate this interface with HKDF-SHA256 and AES-CTR; Appendix~\ref{sec:crypto_parameters} provides the byte-level construction and the parameters.

We rely on authenticated confidential channels between clients and $\mathcal R$, and between $\mathcal R$, $\mathcal S$, and $\mathcal{KC}$. No entity other than $\mathcal R$ learns the association between an authenticated identity and a pseudonym, and no entity other than the client and $\mathcal{KC}$ learns $K_i$.

\subsection{Locality-Sensitive Hashing}

Locality-sensitive hashing (LSH) enables approximate nearest-neighbor search in high-dimensional spaces while preserving distance. \tool uses Euclidean LSH as a distance proxy: it avoids the exact pairwise distances that robust filtering would otherwise require over protected updates.

\begin{definition}[Euclidean LSH~\cite{datar_locality-sensitive_2004}]
	\label{def:lsh}
	For $\mathbf{v} \in \mathbb{R}^d$, the LSH hash function is
	\begin{equation}
		h_{\mathbf{a},b}(\mathbf{v}) = \left\lfloor \frac{\langle \mathbf{a}, \mathbf{v} \rangle + b}{w} \right\rfloor,
	\end{equation}
	where $\mathbf{a} \in \mathbb{R}^d$ has i.i.d. $\mathcal{N}(0,1)$ entries, $b \sim \mathrm{Uniform}[0,w]$, and $w > 0$ is the bucket width, yielding the 2-stable Gaussian case. For $c=\|\mathbf{u}-\mathbf{v}\|_2$, the collision probability is
	\begin{equation}
		\Pr[h_{\mathbf{a},b}(\mathbf{u}) = h_{\mathbf{a},b}(\mathbf{v})] = \int_0^w \frac{1}{c} f\!\left(\frac{t}{c}\right)\!\left(1 - \frac{t}{w}\right) dt,
	\end{equation}
	where $f$ is the density of $|\mathcal{N}(0,1)|$; this probability decreases monotonically with $c$.
\end{definition}

Repeating the hash $K$ times and averaging the indicator of disagreement yields a dissimilarity estimate in $[0,w]$ whose expectation is monotone in $\|\mathbf{u}-\mathbf{v}\|_2$. \tool uses this estimate, not the exact distance, to construct its pairwise proxy. The proxy is therefore a calibrated approximation: Appendix~\ref{sec:lsh_proxy_calibration} measures how well it preserves pairwise ordering and clustering structure relative to exact $\ell_2$ distances. The guarantee we rely on is monotonicity in expectation, not per-pair exactness, and the robustness analysis reflects this.

\subsection{Threat Model}
\label{sec:threat_model}

\noindent\textbf{Client adversary.}
The system has $N$ clients, of which at most $f<N/2$ are Byzantine. Byzantine clients may collude with each other, know \tool's algorithm and all public parameters, observe the global model of every round, and adapt their submissions to prior rounds. They do not hold keys of honest clients, do not collude with any infrastructure role, and do not observe the round's projection seed before committing their updates. A Byzantine client may submit any residue in $\mathbb{Z}_p^d$; it need not follow the honest encoding path. The $f<N/2$ bound is the formal threat model; the $50\%$ experiments in Section~\ref{sec:evaluation} are a labeled boundary stress test beyond this bound.

\noindent\textbf{Infrastructure trust.}
\tool uses a three-party architecture with an Aggregation Server $\mathcal S$, a Shuffler $\mathcal R$, and a Key Center $\mathcal{KC}$. All three are honest-but-curious, pairwise non-colluding, non-colluding with clients, and connected by authenticated confidential channels. This separation is what prevents any single server-side entity from combining an identity, a mask, and a masked update. Specifically, $\mathcal R$ learns participation and retains the identity--handle association but not the keys; $\mathcal{KC}$ holds the keys but receives no masked update or projection; $\mathcal S$ receives pseudonymous masked updates and the per-client projections and retained-cluster centroids that the protocol releases. An infrastructure role colluding with a client is outside our model.

\noindent\textbf{Post-submission projection sampling.}
\label{sec:post_submission_sampling_prelim}
The Shuffler fixes the round-$t$ batch and rejects further submissions before sampling the round's projection seed $\xi_t$, which it releases only to $\mathcal S$ and $\mathcal{KC}$. No client receives $\xi_t$ in any round. This ordering is enforced by $\mathcal R$ under the honest-but-curious assumption, not by a cryptographic commitment. It rules out evasion tailored to the realized projection matrix, but not attacks staying close to benign updates in full-dimensional space; iDBHC and CRA address the latter.

\noindent\textbf{Model boundaries.}
Our model covers collusion among clients and adaptation across rounds, and it assumes that infrastructure roles follow the protocol and do not collude with clients. Because handles are stable, $\mathcal{KC}$ can associate a handle’s records and cluster assignments across rounds; the handle carries no authenticated identity, so this association does not link a cluster member to a client account. Re-identification from external side information or from behavioral linkage across rounds is outside the model.

\subsection{Scope of Guarantees}
\label{sec:scope_guarantees}

The paper separates two kinds of statements. Confidentiality is stated relative to an explicit leakage profile: the guarantee is that the server learns nothing beyond the profile, and the profile itself (projections, cluster assignments, and centroids for clusters of size at least $k_{min}$) is what the protocol is designed to release, with its reconstruction risk quantified empirically in Section~\ref{sec:privacy_views}. Robustness is stated in two tiers: trusted-reference clipping bounds the aggregate for \emph{any} retained partition, while stronger suppression follows from the realized CRA score gap (Theorem~\ref{thm:sketch_aggregation_robustness}) and convergence from a reference-controlled aggregation-error budget (Theorem~\ref{thm:convergence_radar}), whose conditions are made explicit and exercised under coordinated white-box attacks in Section~\ref{sec:robustness_boundaries}. Both tiers are properties of the aggregation stage, and neither requires iDBHC to produce a particular partition.

\section{Problem and Motivation}
\label{sec:motivation}

\subsection{Three Criteria for Robust Private Aggregation}
\label{sec:criteria}

We assess whether a robust private aggregation design is practical along three criteria: the \textit{robustness signal} it exposes, the \textit{efficiency} of obtaining that signal, and the \textit{privacy mechanism} that determines what the server observes. The first decides which attacks a design can detect, the second decides whether detection is affordable at scale, and the third decides what the design leaks in exchange. The three are coupled: a stronger signal usually costs more to compute or leaks more, and a cheaper mechanism usually exposes a weaker signal.

\noindent\textbf{Robustness signal.} Robust rules differ in which statistics they need. Distance-based rules compare updates pairwise and are effective against outliers that lie far from the benign distribution~\cite{blanchard_machine_2017,yin_byzantine-robust_2018}. Direction-based rules compare the angle between an update and a reference, which is what defeats sign-flipping and inner-product manipulation~\cite{cao_fltrust_2021,xie_fall_2020}. Magnitude-based rules compare update norms, which is what defeats scaling attacks and norm-inflated poisoning~\cite{cao_fltrust_2021,bagdasaryan_how_2020}. A design that exposes only one of the three signals can be evaded by attacks that preserve the others~\cite{baruch_little_2019,shejwalkar_manipulating_2021}.

\noindent\textbf{Efficiency.} We separate two costs. Communication is dominated by the per-client upload and by any server-side exchange that scales with the client count. Computation is dominated by the cryptographic operations performed per client per round. We call a design efficient when both costs remain within a small constant factor of plain masked aggregation, so that robust filtering preserves the overhead profile of the masking layer it builds on.

\noindent\textbf{Privacy mechanism.} The mechanism determines which information about individual updates reaches the server. HE and FE keep updates encrypted but require nonlinear operations to be expressed as expensive circuits. Secret sharing removes single-server trust but increases communication with the number of shares. Additive or key-homomorphic masking is cheap but, by itself, supports only linear aggregation. Each mechanism thus induces a distinct leakage profile, and deployments differ in the profiles they tolerate.

\subsection{Where Existing Designs Fall Short}
\label{sec:landscape}

\begin{table}[t]
	\centering
	\scriptsize
	\setlength{\tabcolsep}{0.4pt}
	\renewcommand{\arraystretch}{0.75}
	\caption{Comparison of robust aggregation schemes.}
	\label{tab:baseline_comparison}
	\begin{tabularx}{\columnwidth}{@{}>{\raggedright\arraybackslash}m{0.155\columnwidth} *{4}{>{\centering\arraybackslash}m{0.124\columnwidth}} >{\centering\arraybackslash}X@{}}
		\toprule
		\multirow{2}{*}{\textbf{Scheme}} & \multicolumn{3}{c}{\textbf{Robustness signal}} & \multirow{2}{*}{\textbf{Efficiency}} & \multirow{2}{=}{\centering\textbf{Privacy mechanism}} \\
		\cmidrule(lr){2-4}
		& \textbf{Dist.} & \textbf{Dir.} & \textbf{Mag.} & & \\
		\midrule
		\makebox[\linewidth][l]{\cite{ma_shieldfl_2022,miao_privacy-preserving_2022,zeng_esfl_2025}} & \xmark & \cmark & \xmark & \xmark & HE or FE \\
		\midrule
		\makebox[\linewidth][l]{\cite{so_byzantine-resilient_2021,zhang_lsfl_2023,herath_dsfl_2025,hou_priroagg_2025}} & \cmark & \xmark & \xmark & \xmark & Secret sharing \\
		\midrule
		\cite{jia_hpe_lsh_2026,cheng_lshfed_2026} & \cmark & \cmark & \xmark & \cmark & Additive masking \\
		\midrule
		\cite{zhao_clusterguard_2026} & \xmark & \cmark & \cmark & \cmark & KHPRF masking \\
		\midrule
		\rowcolor{gray!10}
		\textbf{Ours} & \cmark & \cmark & \cmark & \cmark & \mbox{PRF masking and shuffling} \\
		\bottomrule
	\end{tabularx}
	\par\smallskip
	\parbox{\columnwidth}{\scriptsize \textit{Note.} Dist.\ denotes distance or its proxy; Dir.\ denotes directional similarity; Mag.\ denotes magnitude information. A signal may be used for grouping, scoring, filtering, or weighting. Efficiency denotes qualitatively low overhead in both communication and computation, not a measured ranking.}	
\end{table}

Table~\ref{tab:baseline_comparison} places representative schemes on these criteria. Three gaps stand out. First, encryption-based schemes evaluate directional similarity over protected updates but pay for each nonlinear operation, so their cost grows with model dimension and client count. Second, secret-sharing schemes support distance-based detection but multiply communication through pairwise shares. Third, masking-based schemes are inexpensive in both communication and computation but expose fewer signals: HPE-LSH~\cite{jia_hpe_lsh_2026} combines Euclidean-distance and cosine-similarity hashes and retains the intersection of the two largest clusters, LSHFed~\cite{cheng_lshfed_2026} compares LSH bit strings of gradients against a reference, and ClusterGuard~\cite{zhao_clusterguard_2026} scores randomly formed groups by direction and magnitude. None of them uses distance, direction, and magnitude together while keeping both costs low. RADAR is designed to close this gap.

\subsection{Three Obstacles}
\label{sec:obstacles}

\noindent\textbf{\Oone: cheap robust statistics do not come for free.}
Distance and similarity are nonlinear in the update, and evaluating them over HE or FE ciphertexts requires ciphertext expansion, deep circuits, or per-pair interaction; even lightweight masking frameworks support only linear aggregation, because a mask that cancels under summation does not cancel under a comparison. A natural fix is to release a low-dimensional linear sketch instead of the update. That fix introduces a second problem: if a client knew the round's projection matrix before submitting, it could add a perturbation in the matrix's null space, leaving its sketch and LSH signature unchanged while altering the full-dimensional update that is later aggregated. Since $K\ll d$, the null space is large and such an evasion is cheap. The obstacle is thus twofold: robust statistics are expensive to compute over protected updates, and any cheap substitute must be chosen so that it cannot be steered.

\noindent\textbf{\Otwo: benign heterogeneity looks like an attack.}
Under Non-IID data, benign updates form several clusters of different densities, and stealthy attacks such as ALIE and Min-Max are designed to sit inside the benign distance envelope. A rule that keeps only the largest cluster discards benign minority clients, while a rule that keeps everything lets a coordinated cluster through. The obstacle is that clustering quality and trust assignment are conflated: one stage must both group similar clients and decide whom to trust, and can do neither well when benign and malicious updates overlap.

\noindent\textbf{\Othree: per-client scoring is linear in the client count.}
Scoring each update against a trusted reference costs $O(Nd)$ per round, and secret-sharing designs that compare clients pairwise cost $O(N^2)$ communication. When updates form only a few behavioral groups, most of this work is redundant. The obstacle is that evaluation granularity is fixed at the client, even when the decision only needs to be made at the group level.

These obstacles compound. Cryptographic cost discourages robust detection, which pushes designs toward weaker signals; weaker signals force per-client scoring, reintroduc-ing the linear bottleneck that masking was meant to avoid.

\subsection{Design Insights}
\label{sec:insights}

Each insight below targets one obstacle, and we state its cost alongside its benefit.

\noindent\textbf{Insight 1 (targets \Oone): recover a linear sketch chosen after submission.}
Because a masked update's projection decomposes into the projection of the update and that of its mask, the Key Center can return only projected mask terms, and the server obtains a $K$-dimensional projection per client by subtraction with $K\ll d$. To keep this sketch from being steered, the Shuffler freezes the round's batch before sampling the projection seed and never reveals it to clients, so the sketch measures the same ciphertext that is later aggregated. The cost is that the server observes a per-client projection layer, which we treat as part of the leakage profile and measure, and that the ordering is enforced procedurally rather than cryptographically.

\noindent\textbf{Insight 2 (targets \Otwo): separate grouping from trust.}
\phantomsection\label{sec:grouping_rationale}
A single stage cannot both group overlapping updates and decide whom to trust. iDBHC groups clients by update similarity, retains multiple density-consistent candidates including benign minority clusters, and does not label anyone as malicious; CRA then scores the resulting centroids by direction and magnitude against a trusted reference and softly down-weights low-trust clusters. The cost is that a centroid mixing benign and malicious clients receives one score. Our bounds hold for any partition, but mixed clusters narrow the realized score gap and move their benign members into the approximation error, so grouping quality affects how tight the bounds are.

\noindent\textbf{Insight 3 (targets \Othree): score groups, not clients.}
Because CRA operates on $C$ centroids rather than $N$ updates, the final trust-scoring and weighted-aggregation stage no longer grows linearly in the client count. The cost is that the number of centroids depends on how well iDBHC separates the updates, so the saving is realized only when clusters are not degenerate.

Taken together, these insights yield a design that uses distance, direction, and magnitude while keeping both communication and computation close to masked aggregation.

\section{Design of \tool}
\label{sec:methodology}

This section describes the protocol. It separates identity handling, key management, and aggregation across a Shuffler $\mathcal{R}$, a Key Center $\mathcal{KC}$, and an Aggregation Server $\mathcal{S}$, and combines three mechanisms: PRF-based additive masking with authorized unmasking, projection recovery under post- submission sampling, and cluster-level robust aggregation.

\begin{figure*}[!t]
	\centering
	\fbox{\begin{minipage}{\dimexpr\textwidth-2\fboxsep-2\fboxrule\relax}
			\footnotesize
			{\centering\textbf{\tool}\par}
			\newcommand{\radarstep}{\par\noindent\hangindent=1.2em\hangafter=1\relax}
			\raggedright
			\smallskip
			\noindent\begin{minipage}[t]{0.485\linewidth}
			\raggedright
			\noindent\textbf{Inputs:} client updates $\{\mathbf w_i^t\}_{u_i\in\mathcal U}$, trusted reference update $\mathbf w_{\mathcal S}^t$, and public parameters.\par
			\noindent\textbf{Output:} global update $\mathbf w_{\mathrm{global}}^t$.\par
			\noindent All mask arithmetic is modulo $p$.\par
			\smallskip
			\noindent\textbf{One-time Setup.}\par
			\radarstep\textbf{$\mathcal{KC}$:} Publish PRF and encoding parameters and a unique training-session identifier.\par
			\radarstep\textbf{$\mathcal R$:} Authenticate each $u_i$, assign a stable random $\lambda$-bit handle $\rho_i$, privately provide it to $u_i$, and retain $i\leftrightarrow\rho_i$.\par
			\radarstep\textbf{$u_i$, $\mathcal{KC}$:} Establish an independent secret key $K_i$ through $\mathcal R$ as a metadata-stripping, end-to-end confidential relay; $\mathcal{KC}$ stores only $\mathcal K_{\mathcal{KC}}[\rho_i]=K_i$.\par
			\smallskip
			\noindent\textbf{Phase 1: Shuffled Masked Submission.}\par
			\radarstep\textbf{$u_i$:} Set $x_i^t=\operatorname{EncodeCtx}(\tau_t,\rho_i)$, derive $\mathbf m_i^t=\mathsf{PRF}(K_i,x_i^t)$, and mask the update as $\mathbf c_i^t=\operatorname{Encode}(\mathbf w_i^t)+\mathbf m_i^t$. Submit authenticated $(i,t,\mathbf c_i^t)$ to $\mathcal R$ over a confidential channel.\par
			\radarstep\textbf{$\mathcal R$:} Authenticate and fix the round-$t$ batch, reject later submissions, and \emph{only then} sample a fresh seed $\xi_t$ and release it only to $\mathcal S$ and $\mathcal{KC}$ (Sec.~\ref{sec:post_submission_sampling}). Uniformly shuffle the batch, assign fresh pseudonyms $\mathsf{sid}_j^t$, and create $\mathcal M_t[\mathsf{sid}_j^t]=\rho_i$. Strip source metadata; send $(t,\{(\mathsf{sid}_j^t,\mathbf c_j^t)\}_j)$ to $\mathcal S$ and $(t,\mathcal M_t)$ only to $\mathcal{KC}$.\par
			\end{minipage}\hfill
			\begin{minipage}[t]{0.485\linewidth}
			\raggedright
			\noindent\textbf{Phase 2: Projection Recovery and Clustering.}\par
			\radarstep\textbf{$\mathcal S$, $\mathcal{KC}$:} Derive the same LSH vectors $\mathbf a_k^t$, quantized vectors $\bar{\mathbf a}_k^t=\lfloor s_a\mathbf a_k^t\rceil$, and offsets $b_k^t$ from $\xi_t$.\par
			\radarstep\textbf{$\mathcal S$:} Compute $P_{j,k}^t=\langle\mathbf c_j^t,\bar{\mathbf a}_k^t\rangle$ for all $j,k$; request projected masks from $\mathcal{KC}$ using only $(t,\{\mathsf{sid}_j^t\}_j)$.\par
			\radarstep\textbf{$\mathcal{KC}$:} Map pseudonyms to handle-indexed keys via $\mathcal M_t$, regenerate $\mathbf m_i^t$, and return only $u_{j,k}^t=\langle\mathbf m_i^t,\bar{\mathbf a}_k^t\rangle$ for the round's LSH vectors, indexed by pseudonym.\par
			\radarstep\textbf{$\mathcal S$:} Recover projections by subtracting $u_{j,k}^t$ from $P_{j,k}^t$; construct the LSH proxy $D^t$ (Sec.~\ref{sec:lsh_proxy}) and obtain $\mathcal C_{\mathrm{retain}}^t=\mathsf{iDBHC}(D^t;k_{\min})$.\par
			\smallskip
			\noindent\textbf{Phase 3: Cluster Aggregation and Global Update.}\par
			\radarstep\textbf{$\mathcal S$:} For each retained cluster $\mathcal V_\varphi^t$, compute $\mathbf C_\varphi^t=\sum_{\mathsf{sid}_j^t\in\mathcal V_\varphi^t}\mathbf c_j^t$; submit all clusters in one authenticated aggregate-mask request to $\mathcal{KC}$.\par
			\radarstep\textbf{$\mathcal{KC}$:} Accept at most one request per server and round; verify round membership, pairwise disjointness, and $|\mathcal V_\varphi^t|\ge k_{\min}$. Regenerate member masks via handle-indexed keys and return only each cluster's aggregate mask $\mathbf M_\varphi^t$ to $\mathcal S$.\par
			\radarstep\textbf{$\mathcal S$:} Recover centroids $\mathbf w_\varphi^t=\operatorname{Decode}(\mathbf C_\varphi^t-\mathbf M_\varphi^t)/|\mathcal V_\varphi^t|$ and form $\mathcal W^t=\{(\mathbf w_\varphi^t,|\mathcal V_\varphi^t|)\}_\varphi$. Output $\mathbf w_{\mathrm{global}}^t=\mathsf{CRA}(\mathcal W^t,\mathbf w_{\mathcal S}^t;\alpha,\beta,T)$.\par
			\radarstep\textbf{Cleanup:} Expire round pseudonyms and $\mathcal M_t$; $\mathcal R$ retains only registered identity--handle associations.\par
			\end{minipage}\par
	\end{minipage}}
	\caption{The \tool protocol for one FL round.}
	\label{fig:radar_protocol}
\end{figure*}

\subsection{System Overview and Information Flow}
\label{sec:system_overview}

Clients $\mathcal U=\{u_1,\dots,u_N\}$ hold local updates. $\mathcal R$ strips client-identifying information from the records it forwards while privately retaining the identity--handle association. $\mathcal{KC}$ manages independent client PRF keys and returns only mask terms. $\mathcal S$ receives pseudonymous masked updates, recovers anonymous low-dimensional projections, and performs clustering and robust aggregation.

This division fixes each party's observations, and the confidentiality result is stated relative to exactly this in- formation flow. $\mathcal R$ observes masked updates but holds no keys, so under PRF security its view is independent of update contents. $\mathcal{KC}$ holds keys but observes neither masked updates nor projections, so it cannot reconstruct any update. $\mathcal S$ observes only three objects: anonymous $K$-dimensional projections of individual masked updates, retained-cluster partitions, and one centroid per retained cluster. The latter two are released only for clusters that pass the size threshold $k_{\min}=3$; clusters below $k_{\min}$ and points labeled as noise are excluded before any unmask request. No single party holds an identity, a mask, and a masked update simultaneously. Fig.~\ref{fig:radar_protocol} shows the complete step-by-step protocol.

\subsection{PRF-Based Masking and Authorized Unmasking}
\label{sec:mask_protocol}

\noindent\textbf{Mask generation.}
Client $u_i$ and $\mathcal{KC}$ share an independent key $K_i$. The client derives its mask from a context $x_i^t=\operatorname{EncodeCtx}(\tau_t,\rho_i)$, where $\rho_i$ is its opaque handle and $\tau_t=(\texttt{proto},\sigma,t,d,p)$ is a public round tag containing the protocol identifier, a unique session identifier $\sigma$, the round index, and the encoding parameters. Distinct submissions use distinct contexts under the same key, so re-evaluation reproduces the same mask for projection recovery and aggregation. We instantiate this interface with HKDF-SHA256 and AES-CTR in Appendix~\ref{sec:crypto_parameters}.

\noindent\textbf{Masked submission.}
Client $u_i$ encodes its update as $\widehat{\mathbf w}_i^t=\operatorname{Encode}(\mathbf w_i^t)\pmod p$ using public fixed-point parameters, and submits
\begin{equation}
	\mathbf m_i^t=\mathsf{PRF}(K_i,x_i^t),\qquad
	\mathbf c_i^t=\widehat{\mathbf w}_i^t+\mathbf m_i^t\pmod p .
\end{equation}
All mask operations take place in $\mathbb Z_p$; $\operatorname{center}_p$ selects signed representatives in $[-p/2,p/2)$ coordinatewise. A Byzantine client may submit any residue, not constrained to this path.

\noindent\textbf{Authorized unmasking.}
$\mathcal{S}$ excludes noise points and clusters smaller than $k_{\min}=3$ before issuing any unmask request. For each retained cluster $\mathcal V_\varphi^t$, $\mathcal{S}$ requests the aggregate mask. $\mathcal{KC}$ verifies that the requested sets are pairwise disjoint subsets of the round-$t$ client set and satisfy $|\mathcal V_\varphi^t|\ge k_{\min}$, maps each $\mathsf{sid}_j^t\in\mathcal V_\varphi^t$ to handle-indexed keys, regenerates each member's mask, and returns only
\begin{equation}
	\mathbf M_\varphi^t=\sum_{i\in\mathcal V_\varphi^t}\mathsf{PRF}(K_i,x_i^t)\pmod p .
\end{equation}
The server recovers
\begin{equation}
	\widehat{\mathbf W}_{\mathcal V_\varphi}^t
	\equiv\sum_{i\in\mathcal V_\varphi^t}\mathbf c_i^t-\mathbf M_\varphi^t
	\equiv\sum_{i\in\mathcal V_\varphi^t}\widehat{\mathbf w}_i^t\pmod p,
	\label{eq:mask_cancellation}
\end{equation}
and the centroid is $\mathbf w_\varphi^t=\operatorname{Decode}(\widehat{\mathbf W}_{\mathcal V_\varphi}^t)/|\mathcal V_\varphi^t|$. Because \eqref{eq:mask_cancellation} holds modulo $p$ with no approximation, mask cancellation is exact; no rounding residual reaches the server. For each server and round, $\mathcal{KC}$ accepts at most one authenticated unmask request and rejects replayed, out-of-round, duplicate, overlapping, or nested pseudonym sets.

\noindent\textbf{Correctness conditions.}
Let $B_{\mathrm{enc}}=\max_i\|\operatorname{Encode}(\mathbf w_i^t)\|_\infty$. If $|\mathcal V|B_{\mathrm{enc}}<p/2$ for every cluster, centering recovers the signed encoded sum without wraparound, and $\operatorname{Decode}$ returns the exact rational centroid. Appendix~\ref{sec:lsh_dissimilarity} derives a bound on $B_{\mathrm{enc}}$ from gradient clipping and the number of local steps, and shows that our parameters satisfy this condition for all retained clusters, including the $N=2{,}000$ experiments. The condition concerns honest clients only: a Byzantine client can already submit an arbitrary residue, so wraparound grants it no additional capability.

\subsection{Projection Recovery under Post-Submission Sampling}
\label{sec:lsh_proxy}

Exact distance over masked updates would require nonlinear operations over protected data. \tool instead releases a low-dimensional linear sketch, and the design question is when that sketch is chosen.

\begin{lemma}[Projection recovery]
	\label{lem:lsh_projection_recovery}
	Let $\bar{\mathbf a}_k^t=\lfloor s_a\mathbf a_k^t\rceil\in\mathbb Z^d$ be a quantized projection vector shared only between $\mathcal S$ and $\mathcal{KC}$. For record $j$ from client $i$, $\mathcal S$ computes $P_{j,k}^t=\langle\mathbf c_j^t,\bar{\mathbf a}_k^t\rangle\pmod p$, and $\mathcal{KC}$ returns only $u_{j,k}^t=\langle\mathbf m_i^t,\bar{\mathbf a}_k^t\rangle\pmod p$. Then
	\begin{equation}
		\begin{aligned}
			z_{j,k}^t
			&=\operatorname{center}_p\!\left((P_{j,k}^t-u_{j,k}^t)\bmod p\right)\\
			&=\operatorname{center}_p\!\left(\langle\widehat{\mathbf w}_i^t,\bar{\mathbf a}_k^t\rangle\bmod p\right).
		\end{aligned}
	\end{equation}
	If $|\langle\operatorname{Encode}(\mathbf w_i^t),\bar{\mathbf a}_k^t\rangle|<p/2$, this equals the exact signed projection of the encoded update.
\end{lemma}

The identity follows from linearity over $\mathbb Z_p$ and does not depend on the PRF's internal structure.

\phantomsection\label{sec:post_submission_sampling}
\noindent\textbf{Post-submission projection sampling.}
The projection vectors are drawn only after the round's submissions are fixed. $\mathcal R$ authenticates and freezes the round-$t$ batch, rejects later submissions, and only then samples a fresh seed $\xi_t$, which it releases to $\mathcal S$ and $\mathcal{KC}$; they derive $\{\bar{\mathbf a}_k^t,b_k^t\}_{k=1}^{K}$ from it. We refer to this ordering as \emph{post-submission projection sampling}. It has two consequences.
(i)~\emph{Unpredictability at submission.} No client receives $\xi_t$ in any round, so every round-$t$ update is fixed independently of $\{\mathbf a_k^t\}_k$. For any perturbation $\boldsymbol\delta$ a client adds, each unquantized projection $\langle\mathbf a_k^t,\boldsymbol\delta\rangle$ is distributed as $\mathcal N(0,\|\boldsymbol\delta\|_2^2)$, independently across $k$. A Byzantine client therefore cannot place a perturbation in the null space of the round's projection matrix, an evasion that would leave its signature and proxy distances unchanged while altering the update that is later aggregated.
(ii)~\emph{Freshness.} Each round uses an independent seed, so whatever an adversary infers about earlier rounds conveys no information about the current one.

This ordering is procedural, not cryptographic: it relies on $\mathcal R$ executing the prescribed sequence under the honest-but-curious assumption, and on $\mathcal S$ and $\mathcal{KC}$ not disclosing $\xi_t$ to clients. It rules out evasion tailored to the realized projections, but not attacks that stay close to benign updates in the full-dimensional space, which iDBHC and CRA address.

\noindent\textbf{Proxy construction.}
$\mathcal S$ computes the pairwise proxy through
\begin{equation}
	D^t \leftarrow \mathsf{LSHProxy}_{\mathcal S}(\{(\mathsf{sid}_j^t,\mathbf c_j^t)\}_{j=1}^{N},\{u_j^t\}_{j=1}^{N},\tau_t,K,w).
\end{equation}
By Definition~\ref{def:lsh}, the ideal collision probability decreases with Euclidean distance, so the dissimilarity is monotone nondecreasing in expectation. Appendix~\ref{sec:lsh_proxy_calibration} measures how well the proxy preserves pairwise ordering and clustering structure relative to exact $\ell_2$ distances.

\subsection{Improved Density-Based Hierarchical Clustering}
\label{sec:idbhc}

Given the proxy $D$, $\mathcal{S}$ must organize heterogeneous updates into density-consistent groups. Under Non-IID data, benign updates form multiple clusters of varying density, while attackers may mimic benign outliers or form compact malicious groups. K-Means~\cite{macqueen_some_1967} requires a predefined cluster count, DBSCAN~\cite{ester_density-based_1996} is sensitive to a fixed threshold, and HDBSCAN~\cite{mcinnes_hdbscan_2017} degrades where distance concentration weakens density discrimination. We improve DBHC~\cite{latifi-pakdehi_dbhc_2021} as iDBHC (Algorithm~\ref{alg:idbhc}).

\begin{algorithm}[!t]
	\caption{Improved Density-Based Hierarchical Clustering (iDBHC).}
	\label{alg:idbhc}
	\footnotesize
	\DontPrintSemicolon
	\SetAlgoLined
	\LinesNumbered
	\SetKwInOut{Input}{Input}
	\SetKwInOut{Output}{Output}
	\Input{\ Pseudonym set $U=\{\mathsf{sid}_1^t,\dots,\mathsf{sid}_{N}^t\}$, proxy $D^t$, minimum cluster size $k_{\min}=3$}
	\Output{\ Retained pseudonym clusters $\mathcal{C}_{\text{retain}}^t$}
	$D \leftarrow D^t$\;
	\tcp{Step 1: Multi-scale density extraction}
	$\mathcal{D}_{\text{pair}} \leftarrow \{D_{ij} \mid i < j\}$\, $\mathcal{A}_{\epsilon} \leftarrow \{0.01,0.05,0.1,0.2,0.5,0.8\}$;
	$E \leftarrow \{q_{\alpha}(\mathcal{D}_{\text{pair}}) \mid \alpha \in \mathcal{A}_{\epsilon}\}$, $Q_{\epsilon} \leftarrow |E|$, $\mathcal{C}_{\text{init}} \leftarrow \emptyset$\;
	\For{$\epsilon \in E$ in increasing order}{
		\If{$U = \emptyset$}{\textbf{break}}
		$\mathcal{B} \leftarrow \text{DBSCAN}(D[U,U], \epsilon, \text{MinPts}=k_{\min})$\;
		Map each cluster in $\mathcal{B}$ to global indices, add it to $\mathcal{C}_{\text{init}}$, and remove its points from $U$\;
	}
	Add remaining points in $U$ as singletons to $\mathcal{C}_{\text{init}}$\;
	\tcp{Step 2: Medoid-based hierarchical merging}
	$\mathcal{H} \leftarrow []$, $\mathcal{C}_{\text{work}} \leftarrow \mathcal{C}_{\text{init}}$\;
	\While{$|\mathcal{C}_{\text{work}}| > 1$}{
		Compute medoid $u_{\varphi}$ for each cluster $\mathcal{V}_{\varphi} \in \mathcal{C}_{\text{work}}$\;
		Find pair $(\mathcal{V}_a, \mathcal{V}_b)$ minimizing inter-medoid distance $d = D_{u_a,u_b}$\;
		$\mathcal{V}_{\text{new}} \leftarrow \mathcal{V}_a \cup \mathcal{V}_b$\ and append $(d, \mathcal{V}_a, \mathcal{V}_b, \mathcal{V}_{\text{new}})$ to $\mathcal{H}$\;
		$\mathcal{C}_{\text{work}} \leftarrow (\mathcal{C}_{\text{work}} \setminus \{\mathcal{V}_a,\mathcal{V}_b\}) \cup \{\mathcal{V}_{\text{new}}\}$\;
	}
	\tcp{Step 3: Adaptive cut-off via elbow criterion}
	\If{$|\mathcal{H}|<2$}{
		$\mathcal{C}_{\text{final}} \leftarrow \mathcal{C}_{\text{init}}$\;
	}
	\Else{
		$g_t \leftarrow \mathcal{H}[t+1].d - \mathcal{H}[t].d$ for $t=1..|\mathcal{H}|-1$\;
		$t^* \leftarrow \arg\max_t g_t$\ and
		$C^* \leftarrow |\mathcal{C}_{\text{init}}| - t^*$\;
		Replay the first $t^*$ merges in $\mathcal{H}$ from $\mathcal{C}_{\text{init}}$ to obtain $\mathcal{C}_{\text{final}}$ with $C^*$ clusters\;
	}
	\tcp{Retain only clusters meeting minimum size}
	$\mathcal{C}_{\text{retain}}^t \leftarrow \{\mathcal{V}\in\mathcal{C}_{\text{final}}: |\mathcal{V}| \ge k_{\min}\}$\;
	\Return{$\mathcal{C}_{\text{retain}}^t$}\;
\end{algorithm}

\noindent \textbf{Step 1: multi-scale density extraction.} Traditional DBHC derives $\epsilon$ from $k$-nearest-neighbor distances, which fails under distance concentration. iDBHC instead takes candidate $\epsilon$ values from a fixed set of empirical quantiles of the proxy dissimilarities (six levels in our configuration) and runs DBSCAN on the remaining unclustered points in increasing order of $\epsilon$. Dense regions are extracted first and sparser ones later, without a manually fixed global threshold.

\noindent \textbf{Step 2: medoid-based hierarchical merging.} DBHC uses boundary-sensitive linkage, which attackers can manipulate by creating bridge updates between malicious and benign groups. iDBHC merges by medoid distance, $u_{\varphi} = \arg\min_{i \in \mathcal{V}} \sum_{j \in \mathcal{V}} D_{ij}$, rather than by inter-point connectivity, reducing sensitivity to boundary perturbations.

\noindent \textbf{Step 3: adaptive cut-off.} iDBHC records merge distances $\mathcal{H}[t].d$ and applies an elbow criterion to the distance jumps, $t^* = \arg\max_t (\mathcal{H}[t+1].d - \mathcal{H}[t].d)$, yielding a data-dependent cluster count. iDBHC does not label clusters as benign or malicious; CRA makes that decision downstream.

\subsection{Cluster-Based Robust Aggregation}
\label{sec:cra}

Given cluster centroids, $\mathcal S$ should combine them into a global update. Naive averaging is fragile to distribution shift and mimicry poisoning, so CRA (Algorithm~\ref{alg:robust_agg}) applies dual-criteria trust weighting, then reference-centered clipping.

\noindent \textbf{Dual-dimension trust evaluation.} Using a small clean root dataset $\mathcal{D}_0$, $\mathcal{S}$ computes a trusted reference update $\mathbf{w}_{\mathcal{S}}^t$ by local training with the clients' optimizer settings. Each centroid is scored along two dimensions:
\begin{itemize}[leftmargin=*, label=\textbullet, noitemsep, topsep=0pt]
	\item \textit{Directional similarity:} Cosine similarity mapped through
	a parameterized sigmoid: $s_{\text{sim},\varphi} = \sigma\!\left(\alpha \cdot \frac{\langle \mathbf{w}_{\varphi}^t, \mathbf{w}_{\mathcal{S}}^t \rangle}{\|\mathbf{w}_{\varphi}^t\|_2 \|\mathbf{w}_{\mathcal{S}}^t\|_2}\right)$, where $\sigma(x)=\frac{1}{1+e^{-x}}$.
	\item \textit{Magnitude consistency:} Exponential decay penalizing
	norm deviation: $s_{\text{norm},\varphi} = \exp\!\left(-\beta \cdot \left| \frac{\|\mathbf{w}_{\varphi}^t\|_2}{\|\mathbf{w}_{\mathcal{S}}^t\|_2} - 1 \right|\right)$.
\end{itemize}
The trust score is $s_{\varphi} = s_{\text{sim},\varphi} \cdot s_{\text{norm},\varphi}$.

\noindent \textbf{Temperature-scaled weighting.} With $C=|\mathcal{W}^t|$ and $n_{\varphi}$ the size of the cluster represented by $\mathbf{w}_{\varphi}^t$,
\begin{equation}
	w_{\varphi} = \frac{\exp(s_{\varphi} / T) \cdot n_{\varphi}}{\sum_{\psi=1}^{C} \exp(s_{\psi} / T) \cdot n_{\psi}},
\end{equation}
so that low-trust clusters are down-weighted softly rather than removed outright.

\noindent \textbf{Reference-centered clipping.} To bound the influence of any single centroid, CRA clips only the vector used in the final sum: $\widetilde{\mathbf w}_\varphi^t=\mathbf w_{\mathcal S}^t+\operatorname{Clip}_{\|\mathbf w_{\mathcal S}^t\|_2}(\mathbf w_\varphi^t-\mathbf w_{\mathcal S}^t)$ with $\operatorname{Clip}_{R}(\mathbf v)=\mathbf v\min\{1,R/\|\mathbf v\|_2\}$, and outputs $\mathbf{w}_{\text{global}}^t = \sum_{\varphi=1}^{C} w_{\varphi}\widetilde{\mathbf{w}}_{\varphi}^t$. Because every clipped centroid lies within $\|\mathbf w_{\mathcal S}^t\|_2$ of the reference and the CRA weights form a convex combination, the aggregate stays in this ball for any retained partition; Section~\ref{sec:robustness_analysis_summary} states this bound and shows how the realized score gap further limits the adversarial contribution.

\begin{algorithm}[htbp]
	\caption{Cluster-Based Robust Aggregation (CRA).}
	\label{alg:robust_agg}
	\footnotesize
	\DontPrintSemicolon
	\SetAlgoLined
	\LinesNumbered
	\SetKwInOut{Input}{Input}
	\SetKwInOut{Output}{Output}
	\Input{\ Centroid-size pairs $\mathcal{W}^t=\{(\mathbf{w}_{\varphi}^t,n_{\varphi})\}_{\varphi=1}^{C}$, reference $\mathbf{w}_{\mathcal{S}}^t$, parameters $\alpha,\beta,T$}
	\Output{\ Global update $\mathbf{w}_{\text{global}}^t$}
	\If{$\mathcal{W}^t=\emptyset$ \textbf{or} $\|\mathbf{w}_{\mathcal{S}}^t\|_2=0$}{\Return{$\mathbf{w}_{\mathcal{S}}^t$}}
	$C \leftarrow |\mathcal{W}^t|$\;
	\tcp{Dual-dimension trust evaluation}
	\ForEach{$(\mathbf{w}_{\varphi}^t,n_{\varphi})\in\mathcal{W}^t$}{
		$s_{\text{sim},\varphi} \leftarrow \sigma(\alpha \cdot \text{cosine}(\mathbf{w}_{\varphi}^t, \mathbf{w}_{\mathcal{S}}^t))$\;
		$s_{\text{norm},\varphi} \leftarrow \exp(-\beta \cdot |\|\mathbf{w}_{\varphi}^t\|_2/\|\mathbf{w}_{\mathcal{S}}^t\|_2 - 1|)$\;
		$s_{\varphi} \leftarrow s_{\text{sim},\varphi} \cdot s_{\text{norm},\varphi}$\;
	}
	\tcp{Temperature-scaled weighting}
	\ForEach{$\varphi\in\{1,\ldots,C\}$}{
		$w_{\varphi} \leftarrow \frac{\exp(s_{\varphi}/T) \cdot n_{\varphi}}{\sum_{\psi=1}^{C}\exp(s_{\psi}/T) \cdot n_{\psi}}$\;
	}
	\tcp{Reference-centered clipping}
	\ForEach{$\varphi\in\{1,\ldots,C\}$}{
		$\widetilde{\mathbf w}_\varphi^t \leftarrow \mathbf w_{\mathcal S}^t+\operatorname{Clip}_{\|\mathbf w_{\mathcal S}^t\|_2}(\mathbf w_\varphi^t-\mathbf w_{\mathcal S}^t)$\;
	}
	\Return{$\mathbf{w}_{\text{global}}^t \leftarrow \sum_{\varphi=1}^{C} w_{\varphi} \widetilde{\mathbf{w}}_{\varphi}^t$}\;
\end{algorithm}

\section{Theoretical Analysis}
\label{sec:theoretical_analysis}

\subsection{Complexity}
\label{sec:complexity}

Let $C_0=|\mathcal C_{\mathrm{init}}|$, $C=|\mathcal C_{\mathrm{retain}}|$, $N_{\mathrm{ret}}=\sum_{\mathcal V\in\mathcal C_{\mathrm{retain}}}|\mathcal V|\le N$, and $Q_\epsilon\le6$. Setup adds one key agreement per client, $T_{\mathrm{KA}}(\lambda)$ at the client and $O(NT_{\mathrm{KA}}(\lambda))$ at $\mathcal{KC}$. Per round, a client encodes and masks in $O(d)$; $\mathcal R$ authenticates, pseudonymizes, and buffers $N$ submissions in $O(Nd)$; $\mathcal{KC}$ costs $O(NdK)$ for mask regeneration and projection, and $O(N_{\mathrm{ret}}d)$ for aggregate masks, so $T_{\mathcal{KC}}=O(NdK)$. $\mathcal S$ costs $O(NdK)$ for projection recovery, $O(N^2K)$ for the pairwise proxy, $O(N^2\log N+Q_\epsilon N^2+C_0N^2+C_0^3)$ for iDBHC, and $O(N_{\mathrm{ret}}d)$ for centroid recovery and CRA, so $T_{\mathcal S}=O(NdK+N^2(K+\log N)+C_0N^2+C_0^3)$. Communication is $O(Nd)$ on each of the two hops, plus $O(NK+Cd)$ for projection recovery and cluster aggregation, giving $O(N(d+K))=O(Nd)$ when $d\gg K$.

Two terms locate the bottleneck: the $O(NdK)$ costs at $\mathcal{KC}$ and $\mathcal S$ dominate at the model sizes we evaluate, and the $N^2$ term in $T_{\mathcal S}$ comes from the pairwise proxy, which any pairwise density-based method must pay.

\subsection{Security Analysis}
\label{sec:security_analysis_summary}

We summarize the main guarantees of \tool; detailed proofs are given in Appendix~\ref{sec:security_analysis}.

\begin{theorem}[Client-update confidentiality under explicit leakage]
	\label{thm:privacy_under_explicit_leakage}
	Let $\mathbf W=\{\mathbf w_i^t\}_{i,t}$ be the honest-client update sequence and
	\begin{equation}
		\mathcal L_{\mathcal S}(\mathbf W)
		:=
		\Bigl(\{z_{j,k}^t\}_{j,k,t},\ \{\mathcal C_{\mathrm{retain}}^t\}_t,\ \{\mathbf w_\varphi^t\}_{\varphi,t}\Bigr)
		\label{eq:explicit_server_leakage}
	\end{equation}
	the anonymous per-client projections, retained partitions, and retained centroids (i.e., encoded cluster sums and sizes). Assume PRF security for the interface of Section~\ref{sec:mask_protocol}, independent keys, distinct per-submission contexts, and the trust model of Section~\ref{sec:preliminaries}. For any fixed Byzantine behavior, there is a PPT simulator that, given $\mathcal S$'s own inputs (including $\mathbf w_{\mathcal S}^t$ and $\xi_t$), $\mathcal L_{\mathcal S}(\mathbf W)$, and auxiliary inputs independent of $\mathbf W$ (Byzantine state and submissions, round pseudonyms, and Byzantine record positions), outputs a view computationally indistinguishable from $\mathcal S$'s real view.
\end{theorem}

The proof works modulo $p$ and needs no no-wrap condition: replacing honest masks by uniform residues leaves the joint distribution of masked updates, projected-mask responses, and aggregate-mask responses unchanged. The theorem bounds what $\mathcal S$ learns beyond $\mathcal L_{\mathcal S}(\mathbf W)$, not what $\mathcal L_{\mathcal S}(\mathbf W)$ itself reveals; Section~\ref{sec:privacy_views} measures the latter empirically. Appendix~\ref{sec:security_analysis} further shows that $\mathcal R$ and $\mathcal{KC}$ learn only the (handle-indexed) participation pattern and retained partition, and that protocol metadata does not link any pseudonym or handle to a client identity (Proposition~\ref{prop:other_role_leakage} and Corollary~\ref{cor:membership_anonymity}).

\subsection{Robustness in Two Tiers}
\label{sec:robustness_analysis_summary}

\begin{theorem}[CRA safety and Byzantine influence suppression]
\label{thm:sketch_aggregation_robustness}
Fix round $t$ and any retained partition, and let
$\mathbf u_t:=\mathbf w_{\mathrm{global}}^t$ and
$R_t:=\|\mathbf w_{\mathcal S}^t\|_2$. Then
\begin{equation}
\|\mathbf u_t-\mathbf w_{\mathcal S}^t\|_2\le R_t.
\label{eq:cra_reference_stability}
\end{equation}
For analysis only, call a retained cluster \emph{adversarial} if it
contains at least one Byzantine client and \emph{clean} otherwise. Let
$\mathcal C_{\mathcal H}^t$ and $\mathcal C_{\mathcal A}^t$ be the clean
and adversarial retained clusters, $N_{\mathcal H}^t$ and
$N_{\mathcal A}^t$ their total client counts,
$W_{\mathcal A}^t:=\sum_{\varphi\in\mathcal C_{\mathcal A}^t}w_\varphi$
the CRA weight on adversarial clusters, and
$\mathbf u_t^{\mathcal H}$ the aggregate of the clipped clean centroids
under their renormalized CRA weights, with
$\mathbf u_t^{\mathcal H}:=\mathbf w_{\mathcal S}^t$ if
$\mathcal C_{\mathcal H}^t=\varnothing$.
In CRA's fallback branch, set
$\mathbf u_t^{\mathcal H}:=\mathbf w_{\mathcal S}^t$ and
$W_{\mathcal A}^t:=0$. Then
\begin{equation}
\|\mathbf u_t-\mathbf u_t^{\mathcal H}\|_2\le 2R_tW_{\mathcal A}^t,
\label{eq:cra_adversarial_deviation}
\end{equation}
and, whenever $\mathcal C_{\mathcal H}^t$ and $\mathcal C_{\mathcal A}^t$
are both nonempty, the realized score gap
$\Delta_t:=\min_{\varphi\in\mathcal C_{\mathcal H}^t}s_\varphi-
\max_{\varphi\in\mathcal C_{\mathcal A}^t}s_\varphi$ satisfies
\begin{equation}
W_{\mathcal A}^t\le
\frac{1}{1+(N_{\mathcal H}^t/N_{\mathcal A}^t)\exp(\Delta_t/T)}.
\label{eq:cra_byzantine_suppression}
\end{equation}
\end{theorem}

The containment bound \eqref{eq:cra_reference_stability} is
unconditional and holds even for fully mixed clusters. The remaining
bounds isolate the adversarial contribution. CRA never observes
clean/adversarial labels, and $\Delta_t$ is a realized quantity of
either sign: for $\Delta_t>0$, the adversarial weight decays
exponentially in $\Delta_t/T$, whereas for $\Delta_t\le0$, e.g., under
attacks matching benign scores, the bound is no smaller than the
adversarial mass fraction
$N_{\mathcal A}^t/(N_{\mathcal H}^t+N_{\mathcal A}^t)$.
Appendix~\ref{sec:geometric_score_separation} gives directional and
magnitude margins on the retained centroids that guarantee
$\Delta_t>0$. Because any cluster with a Byzantine member counts as
adversarial, $W_{\mathcal A}^t$ upper-bounds the malicious residual
weight reported in Section~\ref{sec:evaluation}.

\begin{theorem}[Convergence under reference-controlled aggregation error]
\label{thm:convergence_radar}
Let $\mathcal H$ be the benign-client set,
$\bar{\mathbf w}_{\mathcal H}^t:=|\mathcal H|^{-1}
\sum_{i\in\mathcal H}\mathbf w_i^t$, and
$F_{\mathcal H}(\boldsymbol\theta)
:=|\mathcal H|^{-1}\sum_{i\in\mathcal H}F_i(\boldsymbol\theta)$,
which we assume is lower bounded by $F_{\mathcal H}^{\star}$ and has an
$L$-Lipschitz gradient. The server update is
$\boldsymbol\theta_{t+1}=\boldsymbol\theta_t-\eta_{\mathrm{eff}}\mathbf u_t$
with effective step $\eta_{\mathrm{eff}}$
(Appendix~\ref{sec:convergence_normalization}).
Let $\mathcal F_t$ be the history before round-$t$ updates and
$\boldsymbol\mu_t:=\mathbb E[\bar{\mathbf w}_{\mathcal H}^t\mid\mathcal F_t]$.
Suppose, almost surely in every round,
\begin{equation}
\|\boldsymbol\mu_t-\nabla F_{\mathcal H}(\boldsymbol\theta_t)\|_2
\le D,\quad
\mathbb E[\|\bar{\mathbf w}_{\mathcal H}^t-\boldsymbol\mu_t\|_2^2
\mid\mathcal F_t]\le V^2,
\label{eq:benign_update_moments}
\end{equation}
for finite constants $D,V\ge0$. With $\mathbf u_t^{\mathcal H}$,
$W_{\mathcal A}^t$, and $R_t$ as in
Theorem~\ref{thm:sketch_aggregation_robustness}, define the benign
approximation error
$\epsilon_{\mathcal H,t}:=
\|\mathbf u_t^{\mathcal H}-\bar{\mathbf w}_{\mathcal H}^t\|_2$ and the
aggregation-error budget
\begin{equation}
\mathcal B_R:=\frac1R\sum_{t=0}^{R-1}
\mathbb E\bigl[(\epsilon_{\mathcal H,t}+2R_tW_{\mathcal A}^t)^2\bigr].
\label{eq:aggregation_error_budget}
\end{equation}
For $\eta_{\mathrm{eff}}=\Theta(R^{-1/2})$ satisfying $0<\eta_{\mathrm{eff}}\le1/(4L)$,
\begin{equation}
\frac1R\sum_{t=0}^{R-1}
\mathbb E\|\nabla F_{\mathcal H}(\boldsymbol\theta_t)\|_2^2
\le O(R^{-1/2})+7D^2+7\mathcal B_R.
\label{eq:byzantine_convergence_summary}
\end{equation}
\end{theorem}

The Byzantine term $2R_tW_{\mathcal A}^t$ inherits the exponential
suppression of Theorem~\ref{thm:sketch_aggregation_robustness} (e.g.,
$T=0.1$, $N_{\mathcal H}^t/N_{\mathcal A}^t=7/3$, and $\Delta_t=0.2$
give $W_{\mathcal A}^t\le0.055$), while $\epsilon_{\mathcal H,t}$
captures clipping and benign clients placed in noise or mixed clusters.
The budget is reference-controlled: $R_t$ sets the clipping radius,
$W_{\mathcal A}^t$ depends on reference-relative scores, and
$\epsilon_{\mathcal H,t}\le r_t+R_t$ with
$r_t:=\|\mathbf w_{\mathcal S}^t-\bar{\mathbf w}_{\mathcal H}^t\|_2$,
so $\mathcal B_R\le\frac1R\sum_t\mathbb E[(r_t+3R_t)^2]$ is finite for
any retained partition.

\section{Evaluation}
\label{sec:evaluation}

To evaluate \tool, we focus on answering the following research questions (RQs).

\noindent\textbf{RQ1 (representative attacks).} Does \tool match or exceed robust baselines under standard poisoning attacks on IID and Non-IID data?

\noindent\textbf{RQ2 (extreme Non-IID).} Does it retain benign minority clients while suppressing attackers under strong label skew, and do iDBHC and CRA in \tool behave as designed?

\noindent\textbf{RQ3 (adaptive attacks).} Does it remain robust when the attacker targets clustering, reference scoring, or both?

\noindent\textbf{RQ4 (privacy).} How much can be reconstructed from masked updates, released projections, and centroids?

\noindent\textbf{RQ5 (system cost).} What do the three roles cost per round, and how does communication scale?

\noindent\textbf{RQ6 (root dataset).} How sensitive is \tool to the size and label distribution of the server's root dataset?

\subsection{Experiment Setup}

Our Python/PyTorch implementation runs on Ubuntu 22.04 LTS with an Intel Core i9-14900K CPU (24 cores) and an NVIDIA GeForce RTX 4090 GPU (24 GB). Datasets, models, attack parameters, baseline configurations, and cryptographic parameters are listed in Appendix~\ref{sec:more_experiment_details}.

\noindent\textbf{Datasets and models.}
We use a two-convolution/two-fully-connected CNN on MNIST~\cite{lecun_gradient-based_1998} and a three-convolution/three-fully-connected CNN on CIFAR-10~\cite{krizhevsky_learning_2009}.

\noindent\textbf{Attacks and baselines.}
We consider Label Flipping (LF)~\cite{bhagoji2019analyzing}, Gaussian Noise (GN)~\cite{blanchard_machine_2017}, ALIE~\cite{baruch_little_2019}, IPM~\cite{xie_fall_2020}, and Min-Max~\cite{shejwalkar_manipulating_2021}, at attacker ratios $P_m\in\{0.1,\dots,0.5\}$. The $P_m=0.5$ setting lies outside the formal $f<N/2$ bound and is a labeled boundary stress test. Baselines are FLTrust~\cite{cao_fltrust_2021}, PriRoAgg with RFA~\cite{pillutla_robust_2022,hou_priroagg_2025}, ESFL~\cite{zeng_esfl_2025}, ClusterGuard~\cite{zhao_clusterguard_2026}, and HPE-LSH~\cite{jia_hpe_lsh_2026}. We exclude DSFL, whose cross-round credit tracking and client exclusion fall outside our fixed-participation setting, and LSHFed, whose public implementation lacked components needed to reproduce the complete protocol at the time of evaluation.

\noindent\textbf{Training.}
Unless stated otherwise, all $100$ clients participate each round and run three local epochs of SGD with momentum $0.9$, batch size $64$, and minibatch gradient clipping to $\ell_2$ norm $10$. Each local call reinitializes SGD without weight decay or carried momentum, and the server uses the same optimizer settings to train its reference update on the root dataset. Learning rates and rounds are in Appendix Table~\ref{tab:datasets_models}.

\noindent\textbf{Data distribution.}
In the IID setting, samples are assigned uniformly so that each client approximates the global label distribution. In the Non-IID setting, client label proportions follow a Dirichlet distribution~\cite{hsu_measuring_2019} with $\alpha_{\mathrm{Dir}}\in\{0.8,0.4,0.1\}$, where smaller values induce stronger skew.

\begin{figure*}[htbp]
	\centering
	\includegraphics[width=\textwidth]{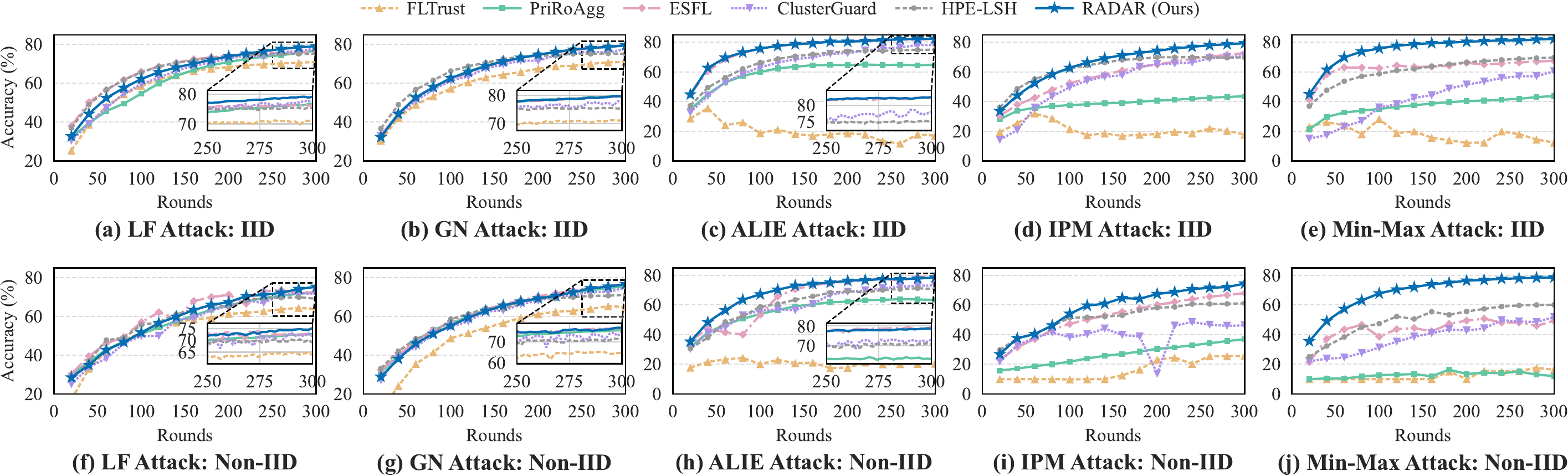}
	\caption{Accuracy under 20\% Byzantine adversaries on CIFAR-10 in both IID and Non-IID settings (Dirichlet $\alpha_{\mathrm{Dir}} = 0.8$).}
	\label{fig:accuracy_cifar}
\end{figure*}

\subsection{Robustness under Representative Attacks}
\label{sec:rq1}

Fig.~\ref{fig:accuracy_cifar} shows CIFAR-10 convergence with $20\%$ attackers, and Table~\ref{tab:accuracy_results} reports mean accuracy over the final five rounds at $10\%$, $30\%$, $40\%$, and $50\%$ attackers.

\begin{table*}[ht]
\centering
\scriptsize
\setlength{\tabcolsep}{2.8pt}
\caption{Comparison of Test Accuracy Under Varying Proportions of Byzantine Clients on MNIST and CIFAR-10.}
\label{tab:accuracy_results}
\resizebox{\textwidth}{!}{%
\begin{tabular}{l c c cccc cccc cccc cccc cccc}
\toprule
\multirow{2}{*}{\textbf{Dataset}} & \multirow{2}{*}{\textbf{Dist.}} & \multirow{2}{*}{\textbf{Method}} & \multicolumn{4}{c}{\textbf{Label Flipping}} & \multicolumn{4}{c}{\textbf{Gaussian Noise}} & \multicolumn{4}{c}{\textbf{ALIE}} & \multicolumn{4}{c}{\textbf{IPM}} & \multicolumn{4}{c}{\textbf{Min-Max}} \\
 &  &  & 10\% & 30\% & 40\% & 50\% & 10\% & 30\% & 40\% & 50\% & 10\% & 30\% & 40\% & 50\% & 10\% & 30\% & 40\% & 50\% & 10\% & 30\% & 40\% & 50\% \\
\hline
\multirow{12}{*}{MNIST} & \multirow{6}{*}{IID} & FLTrust & 96.86 & 96.74 & 96.56 & \underline{96.86} & 96.50 & 96.42 & 95.88 & 96.33 & 96.61 & 96.71 & 96.77 & 96.93 & 96.16 & 96.20 & 96.31 & \underline{95.53} & 96.13 & 96.26 & 96.90 & 95.50 \\
  &  & PriRoAgg & 98.90 & \textbf{98.80} & 96.71 & 42.18 & \underline{98.88} & 98.71 & \underline{98.69} & \underline{98.83} & \underline{98.77} & 58.15 & 11.35 & 12.63 & 98.34 & 93.08 & 63.64 & 10.32 & 98.19 & 94.58 & 72.63 & 84.10 \\
  &  & ClusterGuard & 98.71 & 98.31 & 98.37 & 51.52 & 98.79 & \underline{98.85} & 98.56 & \textbf{98.90} & 98.67 & 21.64 & 10.61 & 10.59 & 98.27 & 91.58 & 9.80 & 9.82 & 97.52 & 97.07 & 91.49 & 91.73 \\
  &  & ESFL & 98.38 & 98.49 & 98.30 & 0.23 & 98.78 & 98.82 & \textbf{98.83} & 98.82 & 98.51 & 98.53 & \textbf{98.59} & \underline{98.54} & \underline{98.75} & \underline{98.03} & \underline{97.29} & 94.59 & 98.11 & \underline{98.42} & \underline{97.47} & \underline{97.44} \\
  &  & HPE-LSH & \underline{98.95} & \underline{98.76} & \textbf{98.59} & 10.78 & \underline{98.88} & 98.81 & 98.63 & 98.70 & 98.75 & \underline{98.67} & \underline{98.57} & 11.35 & 98.64 & 97.15 & 96.59 & 10.20 & \textbf{98.67} & 98.11 & 92.99 & 58.42 \\
  &  & \cellcolor{gray!10} \textbf{\tool (Ours)} & \cellcolor{gray!10} \textbf{98.97} & \cellcolor{gray!10} \textbf{98.80} & \cellcolor{gray!10} \underline{98.45} & \cellcolor{gray!10} \textbf{98.41} & \cellcolor{gray!10} \textbf{98.93} & \cellcolor{gray!10} \textbf{98.95} & \cellcolor{gray!10} \underline{98.69} & \cellcolor{gray!10} 98.40 & \cellcolor{gray!10} \textbf{98.81} & \cellcolor{gray!10} \textbf{98.72} & \cellcolor{gray!10} 98.48 & \cellcolor{gray!10} \textbf{98.65} & \cellcolor{gray!10} \textbf{98.92} & \cellcolor{gray!10} \textbf{98.90} & \cellcolor{gray!10} \textbf{98.69} & \cellcolor{gray!10} \textbf{98.68} & \cellcolor{gray!10} \underline{98.50} & \cellcolor{gray!10} \textbf{98.92} & \cellcolor{gray!10} \textbf{98.07} & \cellcolor{gray!10} \textbf{98.34} \\
\cmidrule(lr){2-23}
  & \multirow{6}{*}{\shortstack{Non-\\IID}} & FLTrust & 95.58 & 95.71 & 95.16 & \underline{95.23} & 95.91 & 94.57 & 94.52 & 95.19 & 95.85 & 95.55 & 95.41 & 95.93 & 95.06 & 92.33 & \underline{92.28} & \underline{93.73} & 94.81 & 94.15 & 96.25 & 95.27 \\
  &  & PriRoAgg & 98.46 & 97.85 & 90.80 & 51.99 & 98.68 & 98.69 & 98.53 & 98.60 & \textbf{98.73} & 65.30 & 11.35 & 18.82 & 97.97 & 86.92 & 9.74 & 9.58 & 98.17 & \underline{97.79} & 96.66 & 74.81 \\
  &  & ClusterGuard & \textbf{98.96} & 97.96 & 97.45 & 66.43 & 97.69 & 98.46 & 98.42 & 98.21 & 97.48 & 9.98 & 10.24 & 10.88 & 98.04 & 93.10 & 10.09 & 10.10 & \underline{98.50} & 97.58 & 94.85 & 97.21 \\
  &  & ESFL & 98.09 & 97.80 & \underline{98.20} & 0.93 & \textbf{98.92} & \underline{98.76} & 98.19 & \textbf{98.99} & 98.22 & 98.15 & 98.10 & \underline{98.23} & 97.92 & \underline{98.21} & 22.24 & 92.15 & \underline{98.50} & 97.07 & \underline{98.00} & \textbf{98.77} \\
  &  & HPE-LSH & \underline{98.61} & \underline{98.71} & \textbf{98.75} & 29.03 & 98.52 & 98.67 & \underline{98.58} & 98.63 & 98.48 & \underline{98.72} & \textbf{98.65} & 11.35 & \underline{98.38} & 86.43 & 86.80 & 9.80 & \textbf{98.56} & 88.30 & 85.69 & 9.58 \\
  &  & \cellcolor{gray!10} \textbf{\tool (Ours)} & \cellcolor{gray!10} 98.27 & \cellcolor{gray!10} \textbf{98.80} & \cellcolor{gray!10} 98.15 & \cellcolor{gray!10} \textbf{98.22} & \cellcolor{gray!10} \underline{98.81} & \cellcolor{gray!10} \textbf{98.79} & \cellcolor{gray!10} \textbf{98.72} & \cellcolor{gray!10} \underline{98.77} & \cellcolor{gray!10} \underline{98.66} & \cellcolor{gray!10} \textbf{98.87} & \cellcolor{gray!10} \underline{98.61} & \cellcolor{gray!10} \textbf{98.38} & \cellcolor{gray!10} \textbf{98.49} & \cellcolor{gray!10} \textbf{98.74} & \cellcolor{gray!10} \textbf{98.44} & \cellcolor{gray!10} \textbf{98.35} & \cellcolor{gray!10} 98.42 & \cellcolor{gray!10} \textbf{98.64} & \cellcolor{gray!10} \textbf{98.52} & \cellcolor{gray!10} \underline{98.54} \\
\midrule
\multirow{12}{*}{CIFAR-10} & \multirow{6}{*}{IID} & FLTrust & 72.15 & 69.06 & 69.80 & 67.64 & 72.01 & 71.11 & 69.16 & 68.41 & 17.05 & 9.82 & 14.34 & 14.68 & 26.82 & 22.51 & 21.83 & 15.30 & 17.60 & 10.00 & 10.00 & 10.00 \\
  &  & PriRoAgg & \underline{78.70} & 73.15 & 56.51 & 45.14 & 79.15 & \textbf{79.59} & \textbf{79.53} & \underline{79.38} & 78.00 & 19.22 & 10.00 & 10.00 & 63.15 & 31.47 & 19.17 & 10.00 & 56.29 & 27.83 & 21.03 & 3.81 \\
  &  & ClusterGuard & 77.15 & \underline{76.01} & 74.80 & \underline{73.92} & 77.44 & 78.33 & 76.61 & 77.52 & 77.21 & 77.81 & 10.00 & 10.00 & 72.76 & 45.37 & \underline{54.18} & 10.00 & 64.56 & 28.56 & 20.25 & 14.87 \\
  &  & ESFL & 75.56 & 75.83 & \underline{74.98} & 4.22 & \underline{79.81} & \underline{79.50} & \underline{79.19} & \textbf{79.89} & \underline{81.79} & \underline{81.48} & \underline{81.41} & \underline{81.21} & \underline{76.71} & \underline{65.58} & 53.88 & \underline{35.72} & 70.45 & 60.46 & 36.99 & \underline{37.61} \\
  &  & HPE-LSH & 75.41 & 74.91 & 46.03 & 46.38 & 75.95 & 75.45 & 74.61 & 74.11 & 75.59 & 75.03 & 74.00 & 10.00 & 74.58 & 59.90 & 53.39 & 10.04 & \underline{74.44} & \underline{62.13} & \underline{58.48} & 10.00 \\
  &  & \cellcolor{gray!10} \textbf{\tool (Ours)} & \cellcolor{gray!10} \textbf{79.46} & \cellcolor{gray!10} \textbf{79.32} & \cellcolor{gray!10} \textbf{78.19} & \cellcolor{gray!10} \textbf{77.56} & \cellcolor{gray!10} \textbf{79.91} & \cellcolor{gray!10} \textbf{79.59} & \cellcolor{gray!10} \textbf{79.53} & \cellcolor{gray!10} 79.36 & \cellcolor{gray!10} \textbf{82.79} & \cellcolor{gray!10} \textbf{82.30} & \cellcolor{gray!10} \textbf{81.91} & \cellcolor{gray!10} \textbf{81.37} & \cellcolor{gray!10} \textbf{79.56} & \cellcolor{gray!10} \textbf{79.10} & \cellcolor{gray!10} \textbf{79.19} & \cellcolor{gray!10} \textbf{79.14} & \cellcolor{gray!10} \textbf{82.47} & \cellcolor{gray!10} \textbf{82.04} & \cellcolor{gray!10} \textbf{81.69} & \cellcolor{gray!10} \textbf{81.07} \\
\cmidrule(lr){2-23}
  & \multirow{6}{*}{\shortstack{Non-\\IID}} & FLTrust & 64.66 & 63.64 & 62.11 & \underline{56.96} & 66.45 & 65.94 & 66.38 & 63.22 & 20.86 & 18.65 & 21.47 & 12.80 & 30.61 & 31.02 & 10.00 & \underline{31.13} & 10.00 & 10.00 & 10.00 & 10.00 \\
  &  & PriRoAgg & \underline{75.07} & 69.41 & 60.52 & 42.26 & 76.10 & 75.09 & \underline{75.39} & 74.24 & 74.64 & 22.95 & 10.00 & 10.00 & 52.59 & 19.92 & 10.20 & 10.00 & 54.41 & 9.74 & 10.00 & 10.24 \\
  &  & ClusterGuard & 74.24 & 69.01 & 68.81 & 55.72 & 74.11 & 72.95 & 74.35 & 73.74 & 72.27 & 73.12 & 10.00 & 10.00 & 66.34 & 34.23 & 10.00 & 10.00 & 59.65 & 31.82 & \underline{37.37} & 20.75 \\
  &  & ESFL & 74.15 & \textbf{72.55} & \textbf{70.87} & 31.66 & \underline{76.17} & \underline{75.91} & \textbf{75.87} & \underline{75.24} & \underline{79.01} & \underline{77.29} & \textbf{77.86} & \underline{27.97} & \underline{72.11} & \underline{53.16} & 10.00 & 16.03 & \underline{68.59} & 16.99 & 35.19 & \underline{39.03} \\
  &  & HPE-LSH & 69.81 & 64.84 & 64.85 & 30.52 & 71.18 & 70.55 & 70.99 & 71.09 & 70.88 & 70.22 & 69.64 & 10.00 & 67.64 & 46.82 & \underline{35.73} & 10.00 & 67.73 & \underline{44.97} & 33.49 & 10.00 \\
  &  & \cellcolor{gray!10} \textbf{\tool (Ours)} & \cellcolor{gray!10} \textbf{75.19} & \cellcolor{gray!10} \underline{72.00} & \cellcolor{gray!10} \underline{70.59} & \cellcolor{gray!10} \textbf{59.59} & \cellcolor{gray!10} \textbf{76.41} & \cellcolor{gray!10} \textbf{75.98} & \cellcolor{gray!10} \textbf{75.87} & \cellcolor{gray!10} \textbf{75.57} & \cellcolor{gray!10} \textbf{79.04} & \cellcolor{gray!10} \textbf{78.00} & \cellcolor{gray!10} \underline{77.69} & \cellcolor{gray!10} \textbf{76.06} & \cellcolor{gray!10} \textbf{73.93} & \cellcolor{gray!10} \textbf{71.52} & \cellcolor{gray!10} \textbf{74.51} & \cellcolor{gray!10} \textbf{73.67} & \cellcolor{gray!10} \textbf{78.50} & \cellcolor{gray!10} \textbf{77.57} & \cellcolor{gray!10} \textbf{76.79} & \cellcolor{gray!10} \textbf{75.88} \\
\bottomrule
\end{tabular}%
}
\par\smallskip
\parbox{\textwidth}{\scriptsize \textit{Note.} The 20\% case is separately illustrated in Fig.~\ref{fig:accuracy_cifar}. Each cell reports the mean test accuracy over the final five rounds. Best and second-best values are bold and underlined.}
\end{table*}

\tool is highest or tied-highest in 63 of the 80 settings and otherwise trails the best method by at most $0.69$ percentage points. Its clearest advantage is under IPM and Min-Max on CIFAR-10, where it exceeds every baseline in both partitions at all attacker ratios: with $40\%$ Non-IID attackers it reaches $76.79\%$ under Min-Max versus $37.37\%$ for the best baseline (ClusterGuard), and $74.51\%$ under IPM versus $35.73\%$ for HPE-LSH and at most $10.20\%$ for the others. HPE-LSH is competitive on MNIST and leads in several settings but degrades at higher Non-IID ratios; at $40\%$ IPM and Min-Max it reaches $86.80\%$ and $85.69\%$, versus $98.44\%$ and $98.52\%$ for \tool. In the $50\%$ boundary stress test on Non-IID CIFAR-10, outside the formal guarantee, \tool retains $75.88\%$ under Min-Max, where HPE-LSH, FLTrust, and PriRoAgg stay near $10\%$, and $76.06\%$ under ALIE, where the best baseline (ESFL) reaches $27.97\%$. The two mechanisms that produce these results are isolated separately below.

\begin{figure}[H]
	\centering
	\includegraphics[width=\columnwidth]{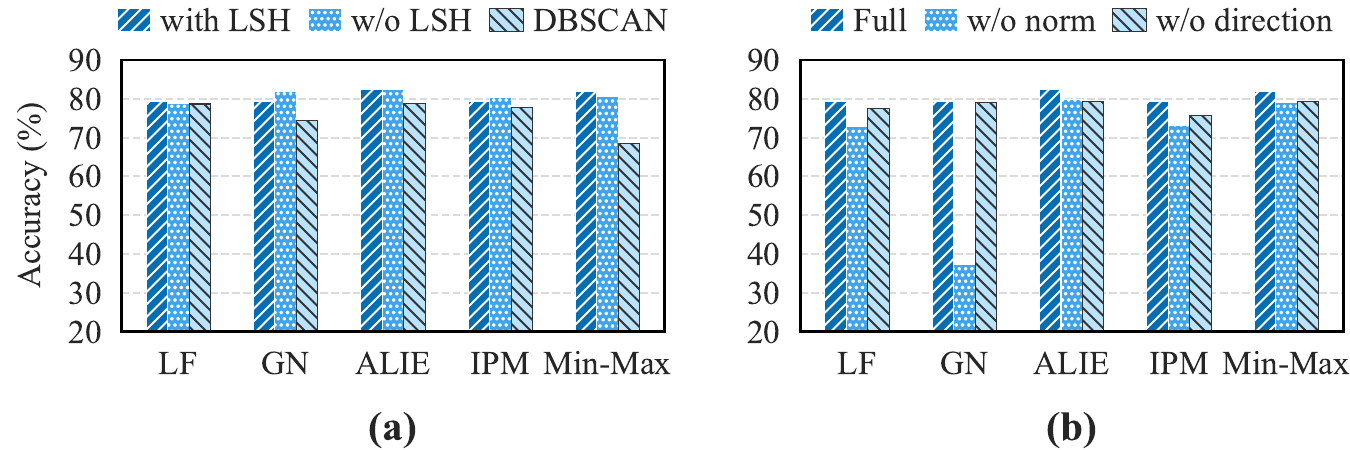}
	\caption{Ablation analysis on CIFAR-10.}
	\label{fig:ablation_combined}
\end{figure}

\noindent\textbf{Ablation.} Fig.~\ref{fig:ablation_combined} isolates the two mechanisms on CIFAR-10 with IID data and $30\%$ attackers.

\noindent\textit{Clustering.}
We compare iDBHC with LSH, iDBHC with exact distances, and DBSCAN. iDBHC is consistently stronger than DBSCAN, especially under ALIE, IPM, and Min-Max; under Min-Max, iDBHC with LSH reaches $82.04\%$ versus $68.50\%$ for DBSCAN. Replacing the proxy with exact distances changes accuracy only slightly across the five attacks, indicating that the proxy preserves the robustness of exact-distance clustering.

\noindent\textit{CRA components.}
Removing magnitude evaluation collapses accuracy on Gaussian Noise from $79.59\%$ to $37.34\%$, and removing directional evaluation causes consistent losses, e.g., from $82.31\%$ to $79.25\%$ on ALIE. The two criteria are therefore complementary, and the full CRA is the most stable variant across attack types.

\subsection{Robustness under Extreme Non-IID Data}
\label{sec:rq2}

\begin{figure}[htbp]
	\centering
	\includegraphics[width=\columnwidth]{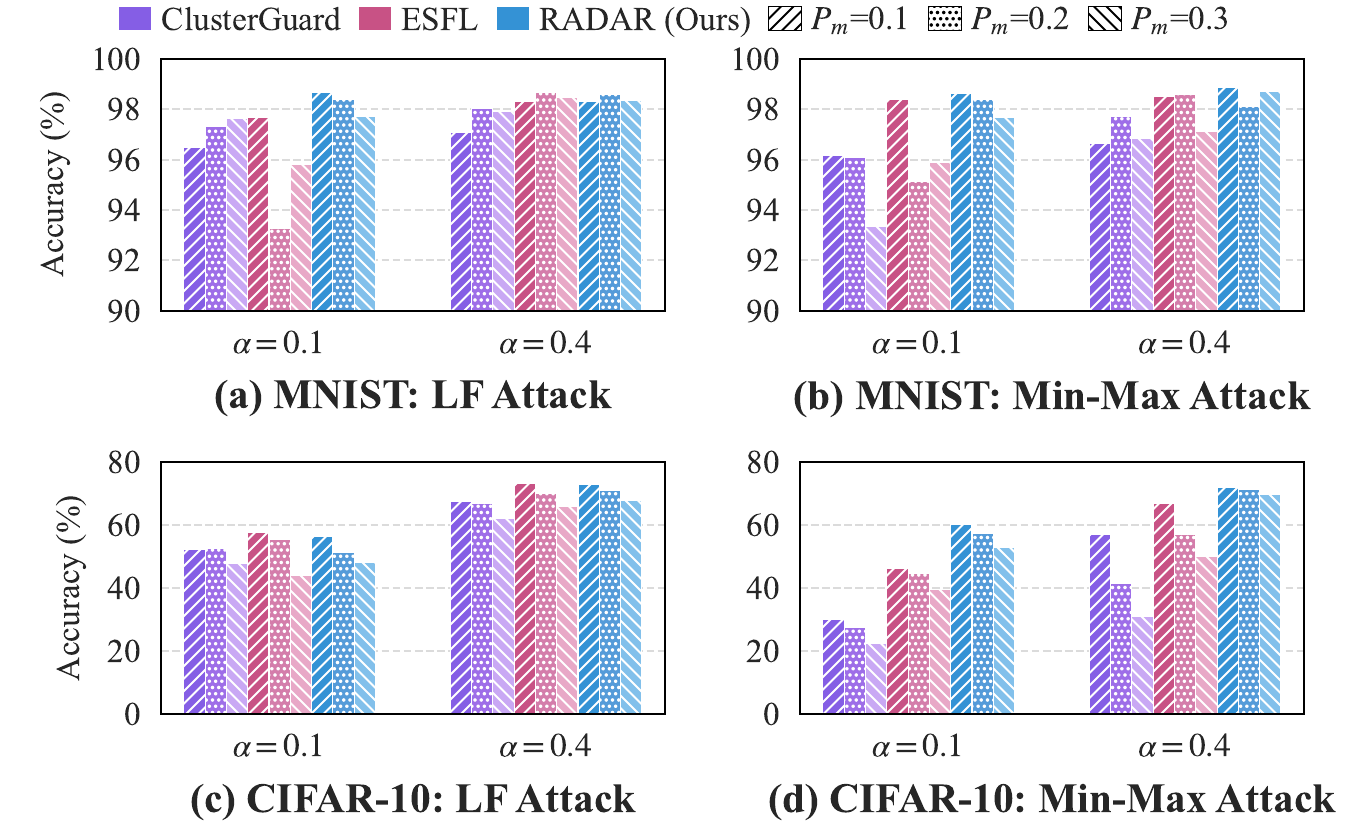}
	\caption{Robustness under extreme Non-IID data.}
	\label{fig:rq2_non_iid_attacker}
\end{figure}

Fig.~\ref{fig:rq2_non_iid_attacker} reports final accuracy under LF and Min-Max with $\alpha_{\mathrm{Dir}}\in\{0.1,0.4\}$ and $P_m\in\{0.1,0.2,0.3\}$; GN, IPM, and ALIE results are in Appendix~\ref{sec:non_iid_robust}. As $P_m$ grows to $0.3$, baselines degrade noticeably under LF, especially at $\alpha_{\mathrm{Dir}}=0.1$, whereas \tool maintains high accuracy. Under Min-Max the gap widens: ClusterGuard drops sharply while \tool retains high accuracy.

\noindent\textbf{Mechanism-level diagnostics.}
Table~\ref{tab:radar_detection_metrics} reports three round-level diagnostics at $P_m=30\%$, chosen to make the division of labor in Section~\ref{sec:grouping_rationale} observable. MRW is the realized $W_{\mathcal A}^t$ of Theorem~\ref{thm:sketch_aggregation_robustness} and therefore measures trust assignment, whereas purity and BRR measure grouping quality. Under ALIE, the retained clusters are perfectly pure, and under the coordinated IPM and Min-Max attacks, purity stays at least $0.949$, while BRR remains between $0.934$ and $0.997$ even at $\alpha_{\mathrm{Dir}}=0.1$. CRA then reduces MRW to $0.023$--$0.067$, far below the $0.30$ that uniform weighting would retain. High purity and BRR show that iDBHC separates attackers while keeping benign minority clusters as candidates; low MRW shows that CRA then suppresses them by weighting.

\begin{table}[htbp]
\centering
\scriptsize
\setlength{\tabcolsep}{1pt}
\caption{Detection Metrics on MNIST and CIFAR-10 Under Extreme Non-IID Settings With 30\% Byzantine Clients}
\label{tab:radar_detection_metrics}
\begin{tabular*}{\columnwidth}{@{\extracolsep{\fill}}c c *{9}{>{\fontfamily{ptm}\selectfont}c}@{}}
\toprule
\multirow{2}{*}{\textbf{Dataset}} & \multirow{2}{*}{$\boldsymbol{\alpha_{\mathrm{Dir}}}$} & \multicolumn{3}{c}{\textbf{ALIE}} & \multicolumn{3}{c}{\textbf{IPM}} & \multicolumn{3}{c}{\textbf{Min-Max}} \\
\cmidrule(lr){3-5}\cmidrule(lr){6-8}\cmidrule(lr){9-11}
 & & MRW\textdownarrow & Pur.\textuparrow & BRR\textuparrow & MRW\textdownarrow & Pur.\textuparrow & BRR\textuparrow & MRW\textdownarrow & Pur.\textuparrow & BRR\textuparrow \\
\midrule
\multirow{2}{*}{MNIST}    & 0.1 & 0.05 & 1.00 & 0.96 & 0.03 & 0.98 & 0.95 & 0.02 & 0.97 & 0.93 \\
                          & 0.4 & 0.06 & 1.00 & 0.97 & 0.05 & 0.98 & 0.94 & 0.03 & 0.98 & 0.95 \\
\midrule
\multirow{2}{*}{CIFAR-10} & 0.1 & 0.03 & 1.00 & 1.00 & 0.04 & 0.98 & 0.94 & 0.02 & 0.96 & 0.96 \\
                          & 0.4 & 0.04 & 1.00 & 0.99 & 0.05 & 0.99 & 0.94 & 0.07 & 0.95 & 0.94 \\
\bottomrule
\end{tabular*}
\par\smallskip
\parbox{\columnwidth}{\scriptsize \textit{Note.} \textbf{MRW} denotes malicious residual weight after soft suppression. \textbf{Pur.} (cluster purity) denotes the fraction matching each retained cluster's dominant type. \textbf{BRR} denotes benign retention rate after clustering, i.e., the fraction of benign clients retained rather than filtered as noise or small-cluster residuals.}
\end{table}

\subsection{Robustness under Adaptive Attacks}
\label{sec:robustness_boundaries}

\noindent\textbf{Attack construction.}
We evaluate three coordinated white-box attacks targeting clustering (Clustering-aware), reference scoring (Reference-aware), or both (RADAR-aware). Let $\bar{\mathbf w}_{\mathcal H}^t$ be the benign mean, $r_{\mathcal H}^t=|\mathcal H|^{-1}\sum_{i\in\mathcal H}\|\mathbf w_i^t-\bar{\mathbf w}_{\mathcal H}^t\|_2$ the benign dispersion, and $\widehat{\mathbf h}_t=-\bar{\mathbf w}_{\mathcal H}^t/\|\bar{\mathbf w}_{\mathcal H}^t\|_2$ for nonzero mean (zero otherwise).

\emph{Clustering-aware.} Vo et al.~\cite{vo_practical_2025} showed that poisoning the grouping of clients can degrade model accuracy in clustered federated learning.
We test whether iDBHC places Byzantine and benign updates in the same cluster when the Byzantine updates are moved toward the benign mean.
Order the Byzantine clients by client index and let $j\in\{1,\ldots,f\}$ denote a client's position in that order.
Let $\mathbf w_j^t$ be the local update of the $j$th Byzantine client in round $t$ before poisoning, and let $\mathbf w_{\mathcal A,j}^t$ be the poisoned update that this client submits.
With $\lambda_j=0.8j/(f+1)$, the submitted update is $\mathbf w_{\mathcal A,j}^t = (1-\lambda_j)\mathbf w_j^t +\lambda_j\bar{\mathbf w}_{\mathcal H}^t + 0.5r_{\mathcal H}^t\widehat{\mathbf h}_t$, so that the interpolation promotes mixed clusters while the shared perturbation opposes the benign mean.

\emph{Reference-aware.} In their adaptive attack on FLTrust, Cao et al.~\cite{cao_fltrust_2021} vary malicious update directions while matching the norm of the trusted reference.
We use this idea to test whether a Byzantine centroid can attain a score close to the benign CRA score while pointing in a different direction.
Let $s_{\mathcal H}^t$ be the CRA score of a nonzero benign mean against $\mathbf w_{\mathcal S}^t$, $\widehat{\mathbf r}_t=\mathbf w_{\mathcal S}^t/\|\mathbf w_{\mathcal S}^t\|_2$, $c_t=\operatorname{clip}_{[-1,1]}\bigl(\alpha^{-1}\log\frac{s_{\mathcal H}^t}{1-s_{\mathcal H}^t}\bigr)$, and $\mathbf q_t\perp\widehat{\mathbf r}_t$ the unit direction of the benign mean's orthogonal component. All Byzantine clients submit $\mathbf w_{\mathcal A}^t = \|\mathbf w_{\mathcal S}^t\|_2
\left(c_t\widehat{\mathbf r}_t - \sqrt{1-c_t^2}\,\mathbf q_t\right)$, a compact cluster whose norm and direction scores target the benign level while its orthogonal component is reversed.

\emph{RADAR-aware.} The $f$ colluders estimate the reference by their mean pre-attack update $\widetilde{\mathbf w}_{\mathcal S}^t$ and define $\widetilde{\mathbf q}_t$ analogously. Each perturbs the direction of its Clustering-aware interpolation $\mathbf b_j^t$ while preserving its norm:
\begin{equation}
	\mathbf w_{\mathcal A,j}^t(\gamma)
	=\|\mathbf b_j^t\|_2\,
	\frac{\mathbf b_j^t-\gamma r_{\mathcal H}^t\widetilde{\mathbf q}_t}
	{\|\mathbf b_j^t-\gamma r_{\mathcal H}^t\widetilde{\mathbf q}_t\|_2}.
	\label{eq:radar_aware_attack}
\end{equation}
For each $\gamma\in\{0,0.5,\ldots,5\}$, the attacker replays \tool with the surrogate reference and a surrogate projection seed, since the round's seed is unknown at submission (Section~\ref{sec:post_submission_sampling}), and selects the $\gamma$ whose replayed aggregate minimizes the inner product with $\bar{\mathbf w}_{\mathcal H}^t$.

\begin{table}[t]
\centering
\scriptsize
\setlength{\tabcolsep}{1pt}
\caption{Adaptive-attack diagnostics on Non-IID MNIST and CIFAR-10 ($\alpha_{\mathrm{Dir}}=0.8$) with $30\%$ Byzantine clients.}
\label{tab:defense_aware_stress}
\begin{tabularx}{\columnwidth}{@{}l >{\raggedright\arraybackslash}p{0.14\columnwidth} l >{\centering\arraybackslash}X c c c@{}}
\toprule
\textbf{Dataset} & \textbf{Attack} & \textbf{Method} & \textbf{Acc. ($\Delta$Acc.)} & \textbf{MRW}$\boldsymbol{\downarrow}$ & \textbf{Purity}$\boldsymbol{\uparrow}$ & \textbf{BRR}$\boldsymbol{\uparrow}$ \\
\midrule
\multirow{9}{*}{MNIST} & \multirow{3}{*}{\shortstack[l]{Clustering-\\aware}} & RADAR & \textbf{98.59} (-0.22) & \textbf{0.21} & \textbf{0.83} & \textbf{0.86} \\
 &  & ESFL & 98.24 (-0.68) & 0.24 & 0.78 & 0.84 \\
 &  & HPE-LSH & 94.40 (-4.12) & 0.34 & 0.81 & 0.21 \\
\addlinespace[2pt]
 & \multirow{2}{*}{\shortstack[l]{Reference-\\aware}} & RADAR & \textbf{98.25} (-0.56) & \textbf{0.26} & \textbf{0.91} & \textbf{0.86} \\
 &  & ClusterGuard & 98.20 (-0.76) & 0.38 & 0.74 & 0.27 \\
\addlinespace[2pt]
 & \multirow{4}{*}{\shortstack[l]{RADAR-\\aware}} & RADAR & \textbf{98.49} (-0.32) & \textbf{0.21} & \textbf{0.89} & 0.85 \\
 &  & ESFL & 98.23 (-0.69) & 0.24 & 0.78 & \textbf{0.93} \\
 &  & HPE-LSH & 93.93 (-4.59) & 0.50 & 0.71 & 0.17 \\
 &  & ClusterGuard & 97.77 (-1.19) & 0.33 & 0.74 & 0.34 \\
\midrule
\multirow{9}{*}{CIFAR-10} & \multirow{3}{*}{\shortstack[l]{Clustering-\\aware}} & RADAR & \textbf{73.19} (-3.22) & \textbf{0.21} & 0.77 & \textbf{0.89} \\
 &  & ESFL & 63.81 (-12.36) & 0.38 & 0.70 & 0.74 \\
 &  & HPE-LSH & 44.41 (-26.77) & 0.39 & \textbf{0.81} & 0.19 \\
\addlinespace[2pt]
 & \multirow{2}{*}{\shortstack[l]{Reference-\\aware}} & RADAR & \textbf{76.55} (+0.14) & \textbf{0.32} & \textbf{0.93} & \textbf{0.84} \\
 &  & ClusterGuard & 68.47 (-5.64) & 0.53 & 0.70 & 0.15 \\
\addlinespace[2pt]
 & \multirow{4}{*}{\shortstack[l]{RADAR-\\aware}} & RADAR & \textbf{73.82} (-2.59) & \textbf{0.28} & \textbf{0.98} & \textbf{0.95} \\
 &  & ESFL & 62.84 (-13.33) & 0.33 & 0.73 & 0.83 \\
 &  & HPE-LSH & 48.00 (-23.18) & 0.58 & 0.69 & 0.14 \\
 &  & ClusterGuard & 59.32 (-14.79) & 0.38 & 0.72 & 0.25 \\
\bottomrule
\end{tabularx}
\par\smallskip
\parbox{\columnwidth}{\scriptsize \textit{Note.} Accuracy is reported in percent; $\Delta$Acc. is the accuracy change in percentage points. Bold indicates the best reported value within each setting. \textbf{Purity} is the majority-label fraction within each method's groups: all KMeans groups for ESFL and pre-filter random groups for ClusterGuard. For HPE-LSH, purity is computed from the union of the E2 and RH clustering results, excluding noise.}
\end{table}

\noindent\textbf{Results.}
Table~\ref{tab:defense_aware_stress} reports accuracy, MRW, purity, and BRR, so that the two tiers of Theorem~\ref{thm:sketch_aggregation_robustness} can be read directly: containment should hold unconditionally, and suppression should track the realized score gap. \tool achieves the highest accuracy and lowest MRW in every setting. Under RADAR-aware on CIFAR-10 it reaches $73.82\%$ versus $62.84\%$ for ESFL, with MRW $0.277$ and BRR $0.945$, versus $0.136$ and $0.250$ for HPE-LSH and ClusterGuard. MRW alone does not determine attack impact, which also depends on direction and magnitude: on CIFAR-10, Reference-aware yields higher MRW than Clustering-aware ($0.320$ versus $0.208$) yet higher accuracy ($76.55\%$ versus $73.19\%$), because mimicking benign updates or the reference to gain weight constrains the poisoning deviation. Where both are evaluated, ClusterGuard's random groups yield lower purity ($0.701$$\sim$$0.743$) and BRR ($0.146$$\sim$$0.335$) than \tool's similarity-based clusters ($0.889$$\sim$$0.982$ and $0.843$$\sim$$0.945$), consistent with the grouping argument of Section~\ref{sec:grouping_rationale}.

\subsection{Privacy Protection against Reconstruction Attacks}
\label{sec:privacy_views}

We evaluate three views with different protection status. The masked-update view is protected by the masking layer: it should not reveal the full-dimensional update. The per-client projection view and retained-cluster centroid view are released by design under the leakage profile of Theorem~\ref{thm:privacy_under_explicit_leakage}; for these we characterize reconstruction risk empirically.

\begin{figure*}[t]
	\centering
	\includegraphics[width=\textwidth]{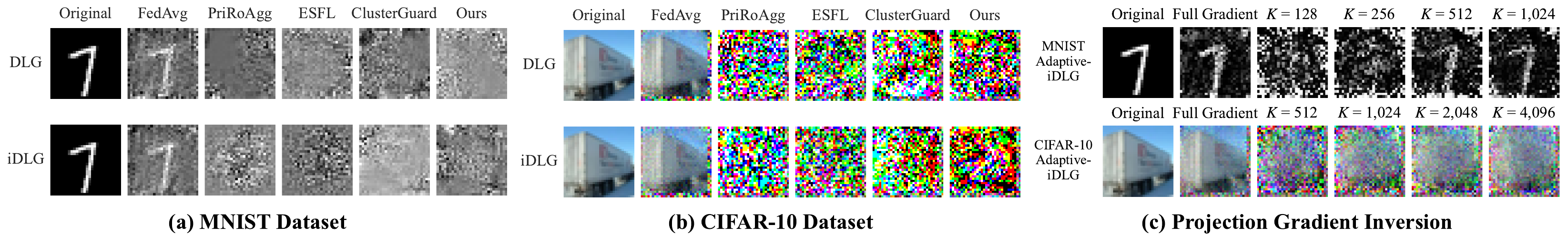}
	\caption{Privacy evaluation. (a)--(b) DLG and iDLG reconstructions. (c) Adaptive-iDLG reconstructions of projection.}
	\label{fig:privacy_evaluation}
\end{figure*}

\noindent\textbf{Masked-update view.}
We run DLG~\cite{zhu_deep_2019} and iDLG~\cite{zhao_idlg_2020} in the most vulnerable setting, batch size $1$, optimizing a dummy image and label with L-BFGS~\cite{nocedal2006numerical} for 200 iterations. Unprotected FedAvg gradients reveal correct labels and recognizable images on MNIST and CIFAR-10, whereas all four protected schemes prevent the attacks from recovering usable visual content or reliable labels (Fig.~\ref{fig:privacy_evaluation}).

\noindent\textbf{Projection view.}
For a client with update $\mathbf g^t\in\mathbb R^d$, the released projection is $\mathbf z^t=\mathbf A^t\mathbf g^t\in\mathbb R^K$, where $\mathbf A^t\in\mathbb R^{K\times d}$ stacks the $K$ projection vectors $\mathbf a_k^t$ of Section~\ref{sec:lsh_proxy} and $\mathbf g^t$ is the client's gradient with respect to the model parameters $\boldsymbol\theta$. We construct Adaptive-iDLG, a known-label variant of iDLG that matches projected rather than full gradients. The attacker optimizes a dummy image $\mathbf u\in\mathbb R^{h\times w\times c}$ and re-derives its gradient $\nabla_{\boldsymbol\theta}\ell(f_{\boldsymbol\theta}(\operatorname{Norm}(\sigma(\mathbf u))),y)$ through the same model $f_{\boldsymbol\theta}$, where $\sigma$ is the elementwise sigmoid that keeps pixels in $[0,1]$, $\operatorname{Norm}$ applies the dataset's normalization, and $y$ is the true label supplied to the attacker:
\begin{equation}
	\min_{\mathbf u}\ \frac{1}{K}\left\|\mathbf A^t\nabla_{\boldsymbol\theta}\ell\!\left(f_{\boldsymbol\theta}(\operatorname{Norm}(\sigma(\mathbf u))),y\right)-\mathbf z^t\right\|_2^2.
	\label{eq:adaptive_idlg}
\end{equation}
The attacker is stronger than the protocol permits: it receives the current model, the exact real-valued matrix $\mathbf A^t$ (not the quantized $\bar{\mathbf a}_k^t$ used in the protocol), exact floating-point projections without quantization or decoding error, and the true label. We run Adam for 500 iterations at learning rate $0.1$ on one batch-size-one sample. Reconstruction improves with $K$ (Fig.~\ref{fig:privacy_evaluation} and Table~\ref{tab:adaptive_idlg_metrics}), yet MNIST is unrecognizable at $K\le256$ and CIFAR-10 remains substantially distorted even at $K=4{,}096$ ($K/d\approx0.76\%$). At \tool's defaults, PSNR~\cite{huynh_thu_scope_2008}/SSIM~\cite{wang_image_2004} are $6.26$~dB/$0.013$ on MNIST and $13.24$~dB/$0.144$ on CIFAR-10. Together with the robustness sensitivity to $K$ in Appendix~\ref{sec:sensitivity_para}, this yields a tunable privacy-robustness trade-off: a smaller $K$ releases fewer linear measurements, whereas a larger $K$ gives clustering a richer distance signal. The defaults keep $K/d$ and reconstruction quality low while preserving robustness.

\begin{table}[htbp]
	\centering
	\scriptsize
	\caption{Reconstruction quality after 500 iterations.}
	\label{tab:adaptive_idlg_metrics}
	\begin{tabular*}{\columnwidth}{@{\extracolsep{\fill}}cccccc@{}}
		\toprule
		\multicolumn{3}{c}{\textbf{MNIST}} & \multicolumn{3}{c}{\textbf{CIFAR-10}} \\
		\cmidrule(lr){1-3}\cmidrule(lr){4-6}
		$K$ & PSNR (dB) & SSIM & $K$ & PSNR (dB) & SSIM \\
		\midrule
		128\textsuperscript{\dag} & 6.26 & 0.013 & 512 & 12.04 & 0.113 \\
		256 & 7.34 & 0.071 & 1,024\textsuperscript{\dag} & 13.24 & 0.144 \\
		512 & 8.82 & 0.283 & 2,048 & 13.94 & 0.281 \\
		1,024 & 10.78 & 0.393 & 4,096 & 14.64 & 0.312 \\
		\bottomrule
	\end{tabular*}
	\par\smallskip
	\parbox{\columnwidth}{\scriptsize \textit{Note.} $\dagger$ denotes RADAR's default.}
\end{table}

\noindent\textbf{Centroid view.}
Because iDBHC groups similar clients, a centroid may lie close to each member's update and reveal more than the centroid of a random group. We therefore test an attacker-favorable, label-homogeneous setting: each client group is drawn from CIFAR-10 label-9 examples only, so that a group of $m$ clients contains $m$ images of the same class. We vary $m\in\{1,3,5,10,20\}$, sample five independent groups for each $m$, and run three attack restarts per group. The attacker observes the centroid $\bar g_m=\frac1m\sum_{i=1}^m\nabla_\theta\ell(f_\theta(x_i),y_i)$, infers the label from its final-layer bias gradient, and optimizes $m$ sigmoid-constrained dummy images whose mean gradient matches $\bar g_m$. In the joint-view variant it also matches each member's $K=1{,}024$ Gaussian projection $\mathbf z_i^t=\mathbf A^t\mathbf g_i^t$. We run Adam for up to 500 iterations and keep the restart with the lowest matching loss.

\begin{figure}[htbp]
	\centering
	\includegraphics[width=\columnwidth]{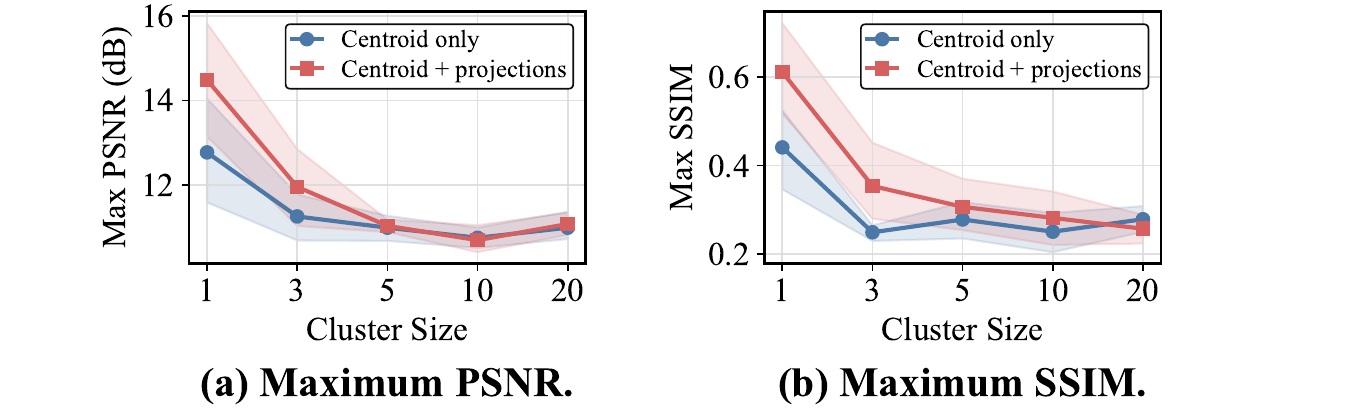}
	\caption{CIFAR-10 centroid inversion on client groups.}
	\label{fig:centroid_leakage}
\end{figure}

Fig.~\ref{fig:centroid_leakage} reports the best-reconstructed member in each group. Relative to the non-releasable $m=1$ baseline, the minimum releasable size $m=k_{\min}=3$ reduces Maximum SSIM/PSNR from $0.441/12.77$~dB to $0.250/11.26$~dB for centroid-only inversion, and from $0.611/14.48$~dB to $0.354/11.96$~dB in the joint view. Even against this attacker, who sees same-class members and inverts exact gradients, the release threshold alone lowers the best-member SSIM by over $40\%$ in both views. Beyond $m=3$, the projections add little: from $m\ge5$ they no longer raise PSNR, and SSIM stays within $0.03$ of centroid-only inversion. A deployment that needs a wider margin can raise $k_{\min}$, at the cost of excluding more small clusters from aggregation.

\subsection{System Overhead}
\label{sec:rq5}

We report cost for all three roles, since the server alone does not determine whether \tool is deployable. Table~\ref{tab:runtime_breakdown} gives the per-round breakdown for $N\in\{200,1{,}000,2{,}000\}$ at $d=10^6$ and $K=0.005d=5{,}000$.

\begin{table}[htbp]
\centering
\scriptsize
\setlength{\tabcolsep}{2.5pt}
\renewcommand{\arraystretch}{1.1}
\caption{Per-Round Runtime Breakdown}
\label{tab:runtime_breakdown}
\begin{tabularx}{\columnwidth}{@{}c c >{\raggedright\arraybackslash}X c c c@{}}
\toprule
\multirow{2}{*}{\textbf{Phase}} & \multirow{2}{*}{\textbf{Entity}} & \multirow{2}{*}{\textbf{Operation}} & \multicolumn{3}{c}{\textbf{Runtime (s)}} \\
\cmidrule(l){4-6}
 & & & $N=200$ & $N=1{,}000$ & $N=2{,}000$ \\
\midrule
1 & $\mathcal{R}$ & Shuffling & 0.01 & 0.02 & 0.10 \\
\midrule
2 & $\mathcal{KC}$ & Projected-Mask Generation & 5.38 & 22.98 & 34.91 \\
 & $\mathcal{S}$ & LSH Proxy Construction & 5.80 & 41.87 & 118.72 \\
 & $\mathcal{S}$ & iDBHC Clustering & 0.08 & 0.58 & 1.64 \\
\midrule
3 & $\mathcal{KC}$ & Cluster-Mask Aggregation & 0.63 & 2.50 & 7.02 \\
 & $\mathcal{S}$ & Cluster Centroid Recovery & 0.40 & 2.89 & 8.19 \\
 & $\mathcal{S}$ & CRA & 0.05 & 0.36 & 1.02 \\
\bottomrule
\end{tabularx}
\end{table}

\noindent\textbf{Per-role cost.}
At $N=2{,}000$, $\mathcal S$ takes $129.57$~s, $\mathcal{KC}$ $41.93$~s, and $\mathcal R$ $0.10$~s. LSH proxy construction accounts for about $91.6\%$ of $\mathcal S$'s runtime across the three client counts ($118.72$ of $129.57$~s at $N=2{,}000$), whereas iDBHC and CRA together take only $2.66$~s ($2.1\%$). Proxy construction is therefore the primary target for improving scalability, and the $O(NdK)$ cost at $\mathcal{KC}$ is the second. $\mathcal{KC}$'s mask regeneration and projection scale with $N$ and $d$ by design, and it does not grow with the number of clusters.

\begin{figure}[htbp]
	\centering
	\includegraphics[width=\columnwidth]{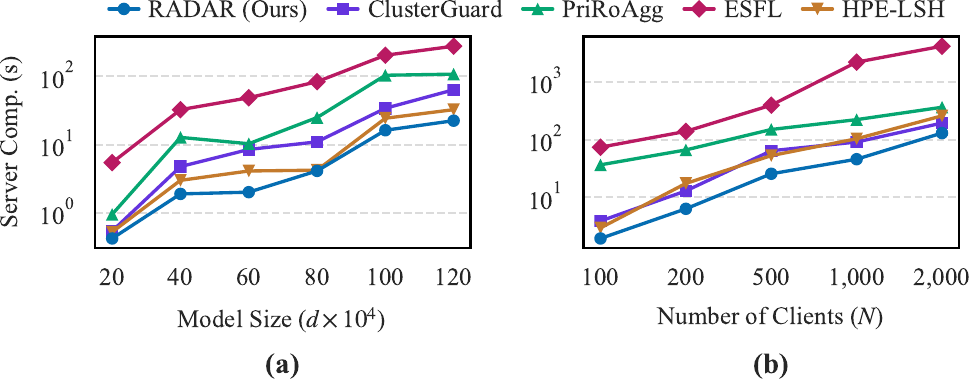}
	\caption{Per-round Aggregation-Server runtime.}
	\label{fig:rq4_time_cost}
\end{figure}

\noindent\textbf{Comparison with baselines.}
Fig.~\ref{fig:rq4_time_cost} compares $\mathcal S$'s per-round runtime with the aggregation overhead of each baseline; for HPE-LSH we measure one edge node processing the same number of updates. With $N=300$ and $d=10^6$, \tool takes $16.26$~s, $33.3\%$ less than HPE-LSH ($24.36$~s), while ClusterGuard, PriRoAgg, and ESFL take $34.08$, $103.68$, and $203.50$~s. As $N$ grows from $100$ to $2{,}000$ at $d=10^6$, \tool rises from $1.94$ to $129.57$~s, $49.6\%$ less than HPE-LSH at $N=2{,}000$ ($257.21$~s), where ClusterGuard, PriRoAgg, and ESFL reach $193.08$, $362.55$, and $4{,}131.25$~s. 

\begin{figure}[htbp]
	\centering
	\includegraphics[width=\columnwidth]{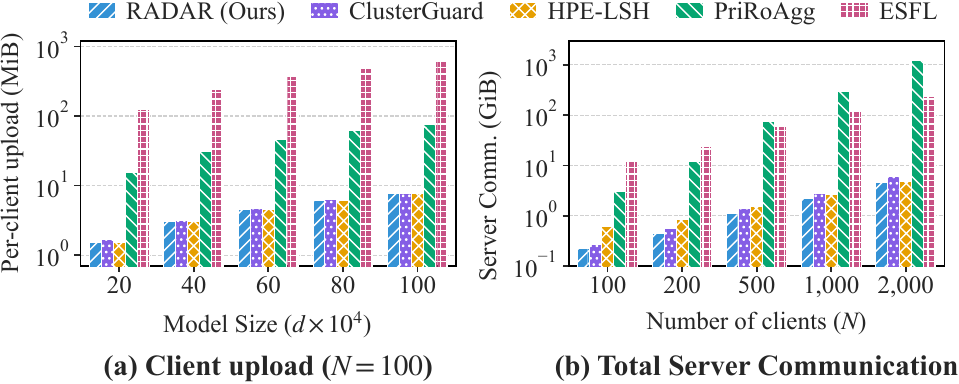}
	\caption{Communication overhead.}
	\label{fig:rq4_comm_overhead}
\end{figure}

\noindent\textbf{Communication.}
Each \tool client uploads one $8d$-byte masked update (Fig.~\ref{fig:rq4_comm_overhead}(a)). At $d=10^6$, this is $7.63$~MiB, comparable to the other masking-based schemes, whereas PriRoAgg and ESFL require $76.29$ and $610.35$~MiB. On the server side, projection recovery adds only the $NK$ projected masks returned by $\mathcal{KC}$. At $d=2\times10^5$ and $N=2{,}000$, total server traffic is $4.49$~GiB for \tool, $4.85$~GiB for HPE-LSH (one edge node plus cloud-to-client model delivery), and $5.92$~GiB for ClusterGuard (Fig.~\ref{fig:rq4_comm_overhead}(b)).
PriRoAgg reaches $1{,}193.58$~GiB with its secret shares.

\subsection{Effect of the Root Dataset}
\label{sec:rq6}

\begin{figure}[htbp]
	\centering
	\includegraphics[width=\columnwidth]{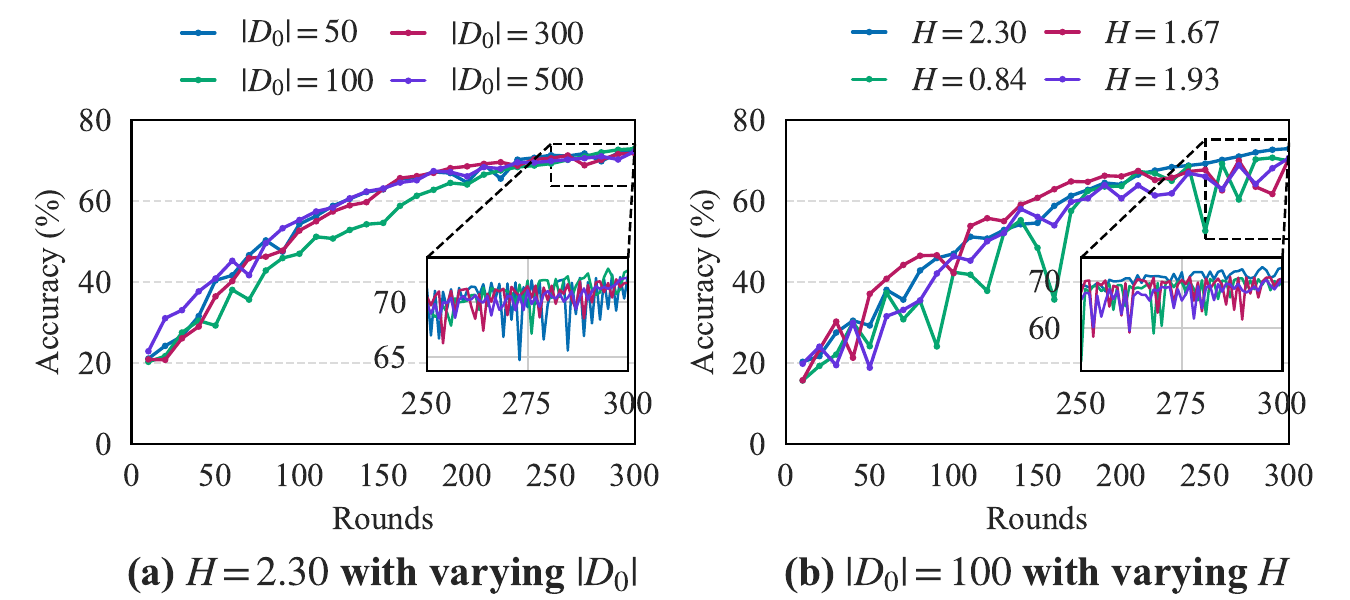}
	\caption{Impact of root dataset size and distribution on CIFAR-10.}
	\label{fig:rq7_root_dataset}
\end{figure}

We vary the sample size $|\mathcal{D}_0|$ and the label distribution (Shannon entropy $H$) of the server-side root dataset. Convergence curves for $|\mathcal{D}_0|\in\{50,100,300,500\}$ are nearly identical (Fig.~\ref{fig:rq7_root_dataset}(a)), so even 50 samples suffice. Under severe class imbalance ($H=0.84$), early rounds fluctuate slightly but the model still converges (Fig.~\ref{fig:rq7_root_dataset}(b)). \tool therefore depends on the root dataset as an explicit trust anchor without being sensitive to moderate variation in its size or skew within the evaluated range.

\section{Related Work}
\label{sec:relatework}

Krum~\cite{blanchard_machine_2017} selects the update with the smallest
sum of squared distances to its nearest neighbors, while
RFA~\cite{pillutla_robust_2022} aggregates updates using their weighted
geometric median. Both are defeated by attacks that stay inside the benign envelope: ALIE~\cite{baruch_little_2019} accumulates a small per-coordinate deviation, IPM~\cite{xie_fall_2020} reverses the update direction, Min-Max~\cite{shejwalkar_manipulating_2021} maximizes perturbation under a distance constraint, and scaling attacks~\cite{bhagoji2019analyzing} manipulate magnitude. Distance alone is therefore insufficient, which motivates our use of distance, direction, and magnitude as complementary signals.

Secure aggregation~\cite{bonawitz_practical_2017,jahani-nezhad_swiftagg_2023} hides individual updates but also hides the signal robust filtering needs. Systems that recover both fall into three families with different cost profiles. MPC and secret sharing~\cite{so_byzantine-resilient_2021,ma_shieldfl_2022,herath_dsfl_2025,hou_priroagg_2025,rathee_elsa_2023} support distance- or norm-based detection but pay for nonlinear operations in shares and for communication growing with the number of shares. Functional encryption~\cite{xu_tapfed_2024,qian_decentralized_2024,zeng_esfl_2025} evaluates similarity in a single round but incurs ciphertext expansion and pairing or high-dimensional exponentiation. Masking~\cite{ma_flamingo_2023,karthikeyan_textsfopa_2025} is cheap but supports only linear aggregation, since a mask that cancels under summation does not cancel under a comparison. \tool keeps masking for its low cost. Because the LSH projection is linear, the server can remove the projected masks to recover each update's low-dimensional projection and cluster clients on the resulting distance proxy; it then unmasks only the centroids of retained clusters and scores them against a trusted reference.

Three recent systems are closest to ours. HPE-LSH~\cite{jia_hpe_lsh_2026} clusters in two LSH spaces and retains the intersection of the two largest clusters; LSHFed~\cite{cheng_lshfed_2026} compares LSH bit strings against a reference within preassigned groups; and ClusterGuard~\cite{zhao_clusterguard_2026} groups clients at random with a verifiable random function. The first two fix their hash vectors before submission, whereas \tool samples the projection after the batch is frozen, so a client cannot tailor its update to the realized hash functions. None of the three retains benign minority clusters: HPE-LSH drops any cluster not among the largest in both spaces, LSHFed's groups do not adapt across rounds, and ClusterGuard's random groups place an attacker in most groups at high attacker ratios, forcing the filter to discard benign members with them. \tool instead down-weights low-scoring clusters rather than discarding them, and bounds the aggregate for any partition.

\section{Conclusion}
\label{sec:conclusion}

We presented \tool, a role-separated framework that keeps client updates masked while exposing only the structure Byzantine filtering needs: a Shuffler removes identities, a Key Center holds PRF keys, and an Aggregation Server recovers LSH projections, groups clients with iDBHC, and weights centroids with CRA. We quantify how much an update's explicit leakage profile reveals. We also prove that clipping bounds the aggregate for any retained partition, and that a realized score gap yields stronger suppression and convergence. On MNIST and CIFAR-10 against five poisoning attacks, \tool is best or tied-best in 63 of 80 settings and remains competitive under coordinated white-box attacks on clustering and reference scoring, while per-client upload stays about $80\times$ below FE-based aggregation and the server pipeline is $49.6\%$ faster than the closest masking-based baseline at $N=2{,}000$.

\renewcommand{\IEEEbibitemsep}{0pt plus .5pt}
\bibliographystyle{IEEEtran}
\bibliography{bib}

\appendices
\section{Notation}
\label{sec:notation}

\begin{table}[htbp]
  \centering
  \caption{Summary of Key Notation}
  \label{tab:notation}
  \scriptsize
  \begin{tabularx}{\columnwidth}{>{\centering\arraybackslash}p{0.18\columnwidth} X}
    \toprule
    \textbf{Notation} & \textbf{Description} \\
    \midrule
    $N,d$ & Number of clients and model-update dimension \\
    $\mathcal S,\mathcal R,\mathcal{KC}$ & Aggregation Server, Shuffler, and Key Center \\
    $p,prec,s_a$ & Message modulus, fixed-point precision, and projection scale \\
    $K,w$ & LSH projection count and bucket width \\
    $\mathbf{w}_i^t \in \mathbb{R}^d$ & Local update of client $i$ in round $t$ \\
    $\mathbf{c}_i^t,\mathbf{m}_i^t \in \mathbb{Z}_p^d$ & Masked update and client mask in round $t$ \\
    $K_i\in\{0,1\}^{\lambda}$ & Independent long-term PRF key of client $i$, indexed at $\mathcal{KC}$ only by $\rho_i$ \\
    $\rho_i,\mathsf{sid}_j^t$ & Stable opaque handle and fresh round-$t$ pseudonym \\
    $\mathcal M_t$ & Shuffler-to-KC map $\mathsf{sid}_j^t\mapsto\rho_i$ \\
    $\tau_t,x_i^t$ & Session-bound round tag and client-specific mask context \\
    $\mathcal{V}_{\varphi}^t$ & Pseudonyms in retained cluster $\varphi$ \\
    $\mathbf{w}_{\mathcal{S}}^t$ & Trusted reference update from server's root dataset \\
    $\alpha,\beta,T$ & CRA directional, magnitude, and temperature parameters \\
    \bottomrule
  \end{tabularx}
\end{table}

\section{Security Analysis}
\label{sec:security_analysis}

\subsection{Proofs for Confidentiality and Anonymity}
\label{sec:privacy_analysis}

We prove client-update confidentiality under explicit server-side leakage (Theorem~\ref{thm:privacy_under_explicit_leakage}), characterize the leakage to $\mathcal R$ and $\mathcal{KC}$ (Proposition~\ref{prop:other_role_leakage}), and establish anonymity of protocol metadata (Corollary~\ref{cor:membership_anonymity}).

\begin{proof}[Proof of Theorem~\ref{thm:privacy_under_explicit_leakage}]
Condition on $\mathcal S$'s public parameters, reference update $\mathbf w_{\mathcal S}^t$, and seed $\xi_t$, sampled after submissions are fixed (Section~\ref{sec:post_submission_sampling}). The leaked projections and $\xi_t$ determine the retained partition. Fix the Byzantine behavior and give the simulator auxiliary inputs comprising Byzantine protocol state and submissions, round pseudonyms, and Byzantine record indices $\mathcal B^t$. These inputs are determined by the fixed Byzantine strategies and $\mathcal R$'s uniform shuffling and fresh pseudonyms, independently of $\mathbf W$; they are not disclosed to $\mathcal S$. Byzantine masks and records remain unchanged throughout. For each record $j$, let $\widehat{\mathbf w}_j^t$ be its encoded update and $\mathbf m_j^t$ its client's mask. For $j\in\mathcal B^t$ from client $i$, use the effective update $\widehat{\mathbf w}_j^t=\mathbf c_j^t-\mathsf{PRF}(K_i,x_i^t)\pmod p$. The proof works modulo $p$; no-wrap conditions only ensure that projections and cluster sums equal their signed integer values.

The server receives messages generated by the following equations, all modulo $p$:
\begin{equation}
\mathbf c_j^t=\widehat{\mathbf w}_j^t+\mathbf m_j^t,\;
u_{j,k}^t=\langle\mathbf m_j^t,\bar{\mathbf a}_k^t\rangle,\;
\mathbf M_\varphi^t=\textstyle\sum_{j\in\mathcal V_\varphi^t}\mathbf m_j^t.
\label{eq:protocol_view_generation}
\end{equation}
The complete view also includes all deterministic downstream computations, with the retained partition derived from the recovered projections and $\xi_t$.

\noindent\emph{Hybrid $\mathcal H_0$ (real).}
This is the real view $\mathsf{View}_{\mathcal S}(\mathbf W)$, generated by \eqref{eq:protocol_view_generation} using the PRF masks $\mathbf m_j^t$.

\noindent\emph{Hybrid $\mathcal H_1$.}
Replace each honest client-context mask by an independent uniform vector $\widetilde{\mathbf m}_j^t\xleftarrow{\$}\mathbb Z_p^d$, keeping $\widetilde{\mathbf m}_j^t=\mathbf m_j^t$ for $j\in\mathcal B^t$. Recompute the messages in \eqref{eq:protocol_view_generation} using these masks. Independent keys, distinct contexts, and PRF security imply $\mathcal H_0\approx_c\mathcal H_1$ via a hybrid over honest keys.

\noindent\emph{Hybrid $\mathcal H_2$ (simulated).}
Given $\mathcal L_{\mathcal S}(\mathbf W)$, $\mathcal S$'s own inputs, and the auxiliary inputs, the simulator reconstructs the retained partition from the leaked projections and $\xi_t$. Here $z_{j,k}^t$ are the centered integer outputs of Lemma~\ref{lem:lsh_projection_recovery}, before LSH rescaling.

It computes updates $\{\breve{\mathbf w}_j^t\}_{j,t}$ satisfying the following constraints for all $j,k$ and retained clusters:
\begin{equation}
\langle\breve{\mathbf w}_j^t,\bar{\mathbf a}_k^t\rangle
\equiv z_{j,k}^t,\;
\sum_{j\in\mathcal V_\varphi^t}\breve{\mathbf w}_j^t
\equiv
\sum_{j\in\mathcal V_\varphi^t}\widehat{\mathbf w}_j^t
\quad (\bmod\ p).
\label{eq:sim_consistency_constraints}
\end{equation}
Fix $\breve{\mathbf w}_j^t=\widehat{\mathbf w}_j^t$ for $j\in\mathcal B^t$ and solve for honest records; the real updates witness feasibility. A deterministic polynomial-time linear-congruence solver, e.g., Smith normal form, handles composite $p$, including $p=2^{63}$. Thus each chosen $\breve{\mathbf w}_j^t$ and the corresponding $\boldsymbol\delta_j^t$ below are fixed.

The simulator samples masks as in $\mathcal H_1$ and recomputes \eqref{eq:protocol_view_generation}, replacing $\widehat{\mathbf w}_j^t$ by $\breve{\mathbf w}_j^t$ and $\mathbf m_j^t$ by $\widetilde{\mathbf m}_j^t$. These messages and their deterministic downstream computations yield $\mathsf{Sim}(\mathcal L_{\mathcal S}(\mathbf W))$.

It remains to show that $\mathcal H_1$ and $\mathcal H_2$ have the same joint distribution. Let $\boldsymbol\delta_j^t:=\widehat{\mathbf w}_j^t-\breve{\mathbf w}_j^t\pmod p$, with $\boldsymbol\delta_j^t=\mathbf0$ for $j\in\mathcal B^t$. By \eqref{eq:sim_consistency_constraints}, these differences satisfy the following congruences for all $j,k$ and retained clusters:
\begin{equation}
\langle\boldsymbol\delta_j^t,\bar{\mathbf a}_k^t\rangle
\equiv 0,\quad
\sum_{j\in\mathcal V_\varphi^t}\boldsymbol\delta_j^t
\equiv \mathbf 0\quad (\bmod\ p).
\label{eq:delta_zero_constraints}
\end{equation}

Apply the translation $\widetilde{\mathbf m}_j^{\prime t}:=\widetilde{\mathbf m}_j^t+\boldsymbol\delta_j^t\pmod p$. For $j\notin\mathcal B^t$, translation by a fixed vector is a bijection of $\mathbb Z_p^d$, so $\widetilde{\mathbf m}_j^{\prime t}$ is uniform whenever $\widetilde{\mathbf m}_j^t$ is uniform; for $j\in\mathcal B^t$, $\boldsymbol\delta_j^t=\mathbf 0$ and the map is the identity on the fixed Byzantine masks. Under this bijection,
\begin{align}
\breve{\mathbf w}_j^t+\widetilde{\mathbf m}_j^{\prime t}
&=\widehat{\mathbf w}_j^t+\widetilde{\mathbf m}_j^t\pmod p,
\\
\langle\widetilde{\mathbf m}_j^{\prime t},\bar{\mathbf a}_k^t\rangle
&=\langle\widetilde{\mathbf m}_j^t,\bar{\mathbf a}_k^t\rangle\pmod p,
\\
\sum_{j\in\mathcal V_\varphi^t}\widetilde{\mathbf m}_j^{\prime t}
&=\sum_{j\in\mathcal V_\varphi^t}\widetilde{\mathbf m}_j^t\pmod p,
\end{align}
where the last two equalities follow from \eqref{eq:delta_zero_constraints}. Hence the complete correlated tuple of masked updates, projected-mask responses, aggregate-mask responses, and all deterministic downstream values has exactly the same distribution in $\mathcal H_1$ and $\mathcal H_2$, so $\mathcal H_1\equiv\mathcal H_2$.

Combining the two steps,
\begin{equation}
\mathsf{View}_{\mathcal S}(\mathbf W)
=\mathcal H_0\approx_c\mathcal H_1
\equiv\mathcal H_2
=\mathsf{Sim}\bigl(\mathcal L_{\mathcal S}(\mathbf W)\bigr).
\label{eq:privacy_hybrid_chain}
\end{equation}
For fixed Byzantine behavior and the same server and auxiliary inputs, equal-leakage honest-update sequences yield computationally indistinguishable server views.
\end{proof}

\begin{remark}[Underdetermination of the projection and cluster-sum leakage]
Consider a retained cluster with $n=|\mathcal V_\varphi^t|$ members under the no-wrap conditions of Appendix~\ref{sec:more_experiment_details}. Over $\mathbb Q$, its projection and cluster-sum equalities define an affine solution space of dimension at least $(n-1)(d-K)$: $n-1$ perturbations can vary independently in the projection null space, and the last preserves the cluster sum. This bound is positive for $n>1$ and $K<d$ but does not imply semantic privacy for structured updates; Section~\ref{sec:privacy_views} evaluates projection leakage empirically.
\end{remark}

\begin{proposition}[Leakage to $\mathcal R$ and $\mathcal{KC}$, and metadata anonymity]
\label{prop:other_role_leakage}
Under the trust model of Section~\ref{sec:preliminaries} and PRF security for the interface in Section~\ref{sec:mask_protocol}, fix a Byzantine behavior. Let
\begin{equation}
\mathcal L_{\mathcal R}(\mathbf W)
:=
\{(i,t): u_i \text{ submits in round } t\}
\label{eq:shuffler_leakage}
\end{equation}
be the participation pattern, and let
\begin{equation}
\begin{aligned}
\mathcal L_{\mathcal{KC}}(\mathbf W)
:={}&\bigl\{(\rho_i,t): u_i \text{ submits in round } t\bigr\}\\
&\cup\ \bigl\{\{\rho_i\}_{i\in\mathcal V_\varphi^t},\,|\mathcal V_\varphi^t|\bigr\}_{\varphi,t}
\end{aligned}
\label{eq:keycenter_leakage}
\end{equation}
be the handle-indexed participation pattern together with the handle-indexed retained partition and cluster sizes. Given each role's own inputs and leakage, PPT simulators reproduce $\mathcal R$'s view up to computational indistinguishability and $\mathcal{KC}$'s view exactly.
\end{proposition}

\begin{proof}
Besides its identity--handle table and randomness (including $\xi_t$), $\mathcal R$ sees only authenticated submissions $(i,t,\mathbf c_i^t)$. Replacing honest masks as in $\mathcal H_1$, via a hybrid over honest keys and PRF security, makes honest records uniform independently of $\mathbf W$, while Byzantine records remain fixed. A simulator sampling these records and replaying $\mathcal R$'s actions therefore satisfies
\begin{equation}
\mathsf{View}_{\mathcal R}(\mathbf W)
\approx_c
\mathsf{Sim}_{\mathcal R}\bigl(\mathcal L_{\mathcal R}(\mathbf W)\bigr).
\end{equation}

$\mathcal{KC}$ sees keys, seed-derived vectors, pseudonym--handle maps, and mask requests with their replies, which contain only PRF outputs and never a masked or plaintext update. Keys and seeds are independent of $\mathbf W$; participation and retained handle sets are specified by \eqref{eq:keycenter_leakage}. Given these sets, the simulator samples fresh one-round pseudonym--handle maps and computes every reply from the keys and requested handles, reproducing the view exactly.
\end{proof}

\begin{corollary}[Membership anonymity of protocol metadata]
\label{cor:membership_anonymity}
The views of $\mathcal S$ and $\mathcal{KC}$ depend on client identities
only through the hidden identity--handle assignment. Under relabeling of
the authenticated identities, the view of $\mathcal S$ is invariant, and
no protocol metadata links a pseudonym, record, or cluster member to a
client identity. The handle-indexed records of $\mathcal{KC}$ reveal a
persistent handle and its retention and cluster companions across
rounds, but not the identity behind it.
\end{corollary}

\begin{proof}[Proof of Corollary~\ref{cor:membership_anonymity}]
By Theorem~\ref{thm:privacy_under_explicit_leakage} and Proposition~\ref{prop:other_role_leakage}, $\mathcal S$'s and $\mathcal{KC}$'s views are simulable from pseudonym- and handle-indexed leakage, respectively. Handles are independent of identities, and fresh pseudonyms are uniform each round; identity relabeling therefore preserves both leakage distributions and hence the views. Persistent handles permit cross-round linkage at $\mathcal{KC}$, without identifying clients. Identity inference using update-dependent leakage and side information remains outside this metadata guarantee.
\end{proof}
\subsection{Proofs for Robustness and Convergence}
\label{sec:robustness_analysis}

This subsection proves Theorem~\ref{thm:sketch_aggregation_robustness}, gives a geometric sufficient condition for a positive CRA score gap, and proves Theorem~\ref{thm:convergence_radar}. The split into clean and adversarial clusters is used only in the analysis; CRA never observes Byzantine labels.

\begin{proof}[Proof of Theorem~\ref{thm:sketch_aggregation_robustness}]
In the fallback branch ($\mathcal W^t=\emptyset$ or $R_t=0$), $\mathbf u_t=\mathbf w_{\mathcal S}^t=\mathbf u_t^{\mathcal H}$ and $W_{\mathcal A}^t=0$, so all claims hold trivially. Otherwise, clipping places every $\widetilde{\mathbf w}_\varphi^t$ in the closed ball $\mathbb B_t$ of radius $R_t$ around $\mathbf w_{\mathcal S}^t$. CRA's weights are positive and sum to one, so $\mathbf u_t$ is a convex combination of points of $\mathbb B_t$, and convexity of $\mathbb B_t$ gives \eqref{eq:cra_reference_stability}.

\emph{Deviation bound.} If $\mathcal C_{\mathcal A}^t=\varnothing$, then $W_{\mathcal A}^t=0$ and $\mathbf u_t=\mathbf u_t^{\mathcal H}$. If $\mathcal C_{\mathcal H}^t=\varnothing$, then $W_{\mathcal A}^t=1$ and $\mathbf u_t^{\mathcal H}=\mathbf w_{\mathcal S}^t$, so \eqref{eq:cra_reference_stability} gives $\|\mathbf u_t-\mathbf u_t^{\mathcal H}\|_2\le R_t\le2R_tW_{\mathcal A}^t$. Otherwise $0<W_{\mathcal A}^t<1$ and $\mathbf u_t=(1-W_{\mathcal A}^t)\mathbf u_t^{\mathcal H}+W_{\mathcal A}^t\mathbf u_t^{\mathcal A}$, where $\mathbf u_t^{\mathcal A}$ aggregates the clipped adversarial centroids under their renormalized weights. Both group aggregates lie in $\mathbb B_t$, so $\|\mathbf u_t-\mathbf u_t^{\mathcal H}\|_2=W_{\mathcal A}^t\|\mathbf u_t^{\mathcal A}-\mathbf u_t^{\mathcal H}\|_2\le2R_tW_{\mathcal A}^t$, proving \eqref{eq:cra_adversarial_deviation}.

\emph{Weight bound.} Let $s_{\mathcal H}^-:=\min_{\varphi\in\mathcal C_{\mathcal H}^t}s_\varphi$ and $s_{\mathcal A}^+:=\max_{\varphi\in\mathcal C_{\mathcal A}^t}s_\varphi$, so $\Delta_t=s_{\mathcal H}^--s_{\mathcal A}^+$, and let $Z_{\mathcal H}^t$ and $Z_{\mathcal A}^t$ be the sums of $n_\varphi e^{s_\varphi/T}$ over clean and adversarial clusters. Then $W_{\mathcal A}^t=Z_{\mathcal A}^t/(Z_{\mathcal H}^t+Z_{\mathcal A}^t)$ increases in $Z_{\mathcal A}^t$ and decreases in $Z_{\mathcal H}^t$, while $Z_{\mathcal H}^t\ge N_{\mathcal H}^te^{s_{\mathcal H}^-/T}$ and $Z_{\mathcal A}^t\le N_{\mathcal A}^te^{s_{\mathcal A}^+/T}$. Hence
\begin{equation}
W_{\mathcal A}^t
\le
\frac{N_{\mathcal A}^te^{s_{\mathcal A}^+/T}}
{N_{\mathcal H}^te^{s_{\mathcal H}^-/T}+N_{\mathcal A}^te^{s_{\mathcal A}^+/T}}
=
\frac{1}{1+(N_{\mathcal H}^t/N_{\mathcal A}^t)e^{\Delta_t/T}},
\label{eq:cra_adversarial_weight_bound}
\end{equation}
which is \eqref{eq:cra_byzantine_suppression}. No assumption on the sign of $\Delta_t$, clustering quality, or the attack is used.
\end{proof}

\paragraph{Geometric score separation}
\phantomsection\label{sec:geometric_score_separation}
The gap $\Delta_t$ is a realized quantity; the following proposition gives sufficient geometric conditions under which it is positive. In the normal branch, let $c_\varphi\in[-1,1]$ be CRA's cosine, with $c_\varphi:=0$ for a zero centroid, and $\rho_\varphi:=\|\mathbf w_\varphi^t\|_2/R_t$, so that $s_\varphi=\sigma(\alpha c_\varphi)\exp(-\beta|\rho_\varphi-1|)$.

\begin{proposition}[Geometric score separation]
\label{prop:geometric_score_separation}
Fix round $t$ with $R_t>0$ and both $\mathcal C_{\mathcal H}^t$ and
$\mathcal C_{\mathcal A}^t$ nonempty. Suppose there exist
$c_{\mathcal A}<c_{\mathcal H}$ in $[-1,1]$ and
$0\le\delta_{\mathcal H}<\delta_{\mathcal A}$ such that every clean
centroid satisfies $c_\varphi\ge c_{\mathcal H}$ and
$|\rho_\varphi-1|\le\delta_{\mathcal H}$, and every adversarial centroid
satisfies $c_\varphi\le c_{\mathcal A}$ or
$|\rho_\varphi-1|\ge\delta_{\mathcal A}$. Then
\begin{equation}
\Delta_t\ge\underline\Delta_t
:=\sigma(\alpha c_{\mathcal H})e^{-\beta\delta_{\mathcal H}}
-\max\bigl\{\sigma(\alpha c_{\mathcal A}),\,
\sigma(\alpha)e^{-\beta\delta_{\mathcal A}}\bigr\},
\label{eq:geo_sep_gap_bound}
\end{equation}
and whenever $\underline\Delta_t>0$,
\eqref{eq:cra_adversarial_weight_bound} holds with $\Delta_t$ replaced
by $\underline\Delta_t$.
\end{proposition}

\begin{proof}
Since $\sigma$ is increasing and $x\mapsto e^{-\beta x}$ is decreasing on $x\ge0$, every clean centroid has $s_\varphi\ge\sigma(\alpha c_{\mathcal H})e^{-\beta\delta_{\mathcal H}}$. An adversarial centroid has $s_\varphi\le\sigma(\alpha c_{\mathcal A})$ if $c_\varphi\le c_{\mathcal A}$, because $e^{-\beta|\rho_\varphi-1|}\le1$, and $s_\varphi\le\sigma(\alpha)e^{-\beta\delta_{\mathcal A}}$ if $|\rho_\varphi-1|\ge\delta_{\mathcal A}$, because $c_\varphi\le1$. This proves \eqref{eq:geo_sep_gap_bound}; the final claim holds because the right-hand side of \eqref{eq:cra_adversarial_weight_bound} decreases in $\Delta_t$.
\end{proof}

\paragraph{Non-convex convergence}
\phantomsection\label{sec:convergence_normalization}
Clients run $S$ local steps with learning rate $\eta$, and updates are normalized as $\mathbf w_i^t=(\boldsymbol\theta_t-\boldsymbol\theta_i^{t,S})/(\eta S)$, with the reference normalized identically. The implementation transmits $\eta S\mathbf w_i^t$ and applies the aggregated delta directly; since CRA is positively homogeneous under a common scaling of client and reference deltas, and the analysis holds for any retained partition, this equals $\boldsymbol\theta_{t+1}=\boldsymbol\theta_t-\eta_{\mathrm{eff}}\mathbf u_t$ with $\eta_{\mathrm{eff}}:=\eta S$.

With $\epsilon_{\mathcal H,t}$ as in Theorem~\ref{thm:convergence_radar}, let $\Gamma_t:=\epsilon_{\mathcal H,t}+2R_tW_{\mathcal A}^t$. By \eqref{eq:cra_adversarial_deviation} and the triangle inequality, for every realization,
\begin{equation}
\|\mathbf u_t-\bar{\mathbf w}_{\mathcal H}^t\|_2
\le\|\mathbf u_t-\mathbf u_t^{\mathcal H}\|_2
+\|\mathbf u_t^{\mathcal H}-\bar{\mathbf w}_{\mathcal H}^t\|_2
\le\Gamma_t.
\label{eq:robust_aggregation_error_bound}
\end{equation}
No round needs to retain a clean cluster: if none is retained in the normal branch, then $\mathbf u_t^{\mathcal H}=\mathbf w_{\mathcal S}^t$, $W_{\mathcal A}^t=1$, and $\Gamma_t=\|\mathbf w_{\mathcal S}^t-\bar{\mathbf w}_{\mathcal H}^t\|_2+2R_t$.

\begin{proof}[Proof of Theorem~\ref{thm:convergence_radar}]
Let $\Lambda_t^2:=\mathbb E[\Gamma_t^2\mid\mathcal F_t]$ and $\mathbf g_t:=\nabla F_{\mathcal H}(\boldsymbol\theta_t)$, so $\mathbb E[\|\mathbf u_t-\bar{\mathbf w}_{\mathcal H}^t\|_2^2\mid\mathcal F_t]\le\Lambda_t^2$ by \eqref{eq:robust_aggregation_error_bound}. By conditional Jensen's inequality and \eqref{eq:benign_update_moments}, the bias $\mathbf m_t:=\mathbb E[\mathbf u_t\mid\mathcal F_t]-\mathbf g_t$ satisfies $\|\mathbf m_t\|_2\le\Lambda_t+D=:b_t$. Since conditional expectation minimizes mean-squared error, $\mathbb E[\|\mathbf u_t-\mathbb E[\mathbf u_t\mid\mathcal F_t]\|_2^2\mid\mathcal F_t]\le\mathbb E[\|\mathbf u_t-\mathbf g_t\|_2^2\mid\mathcal F_t]\le2(\Lambda_t^2+D^2+V^2)=:V_t$.

Following the standard biased-SGD analysis for $L$-smooth objectives~\cite{ajalloeian2020analysis}, $L$-smoothness with $-\langle\mathbf g_t,\mathbf m_t\rangle\le\tfrac12\|\mathbf g_t\|_2^2+\tfrac12b_t^2$ and $\mathbb E[\|\mathbf u_t\|_2^2\mid\mathcal F_t]\le2\|\mathbf g_t\|_2^2+2b_t^2+V_t$ gives
\begin{equation}
\eta_{\mathrm{eff}} M\|\mathbf g_t\|_2^2
\le F_{\mathcal H}(\boldsymbol\theta_t)
-\mathbb E[F_{\mathcal H}(\boldsymbol\theta_{t+1})
\mid\mathcal F_t]+\eta_{\mathrm{eff}} Q_t,
\label{eq:one_step_descent}
\end{equation}
with $M:=\tfrac12-L\eta_{\mathrm{eff}}\ge\tfrac14$ and $Q_t:=(\tfrac12+L\eta_{\mathrm{eff}})b_t^2+\tfrac{L\eta_{\mathrm{eff}}}{2}V_t$ for $0<\eta_{\mathrm{eff}}\le1/(4L)$. Since $b_t^2\le2\Lambda_t^2+2D^2$, $Q_t/M\le7\Lambda_t^2+7D^2+4L\eta_{\mathrm{eff}}V^2$. Taking total expectations, summing over $t=0,\ldots,R-1$, using $F_{\mathcal H}(\boldsymbol\theta_R)\ge F_{\mathcal H}^{\star}$, and applying the tower property $R^{-1}\sum_t\mathbb E[\Lambda_t^2]=\mathcal B_R$ from \eqref{eq:aggregation_error_budget} gives
\begin{equation}
\begin{aligned}
\frac1R\sum_{t=0}^{R-1}
\mathbb E\|\nabla F_{\mathcal H}(\boldsymbol\theta_t)\|_2^2
&\le
\frac{4[F_{\mathcal H}(\boldsymbol\theta_0)-F_{\mathcal H}^{\star}]}
{\eta_{\mathrm{eff}} R}\\
&\quad+7\mathcal B_R+7D^2+4L\eta_{\mathrm{eff}} V^2.
\end{aligned}
\label{eq:nonconvex_convergence}
\end{equation}
Choosing $\eta_{\mathrm{eff}}=\Theta(R^{-1/2})$ with $0<\eta_{\mathrm{eff}}\le1/(4L)$ proves \eqref{eq:byzantine_convergence_summary}.
\end{proof}

\section{More Experiment Details}
\label{sec:more_experiment_details}

Supplementary figures and tables are provided in the \href{https://anonymous.4open.science/r/RADAR-3610/}{anonymous repository}.

\subsection{Implementation}
\label{sec:lsh_dissimilarity}

\label{sec:crypto_parameters}
\begin{table}[htbp]
\centering
\scriptsize
\setlength{\tabcolsep}{0.5pt}
\caption{Protocol Parameters}
\label{tab:crypto_parameters}
\begin{tabularx}{\columnwidth}{>{\raggedright\arraybackslash}p{0.175\columnwidth} X >{\raggedright\arraybackslash}p{0.40\columnwidth}}
\toprule
\textbf{Parameter} & \textbf{Meaning} & \textbf{Setting} \\
\midrule
$p$ & Message modulus & $2^{63}$ \\
$prec$ & Fixed-point precision & $10$ bits \\
\midrule
$\lambda$ & Long-term PRF key length & $256$ bits \\
\midrule
$K$ & LSH projection count & \mbox{$128$ (MNIST), $1{,}024$ (others)} \\
$w$ & LSH bucket width & $10$ \\
$s_a$ & Projection-vector scale & $64$ \\
$k_{\min}$ & Minimum releasable cluster size & $3$ \\
\midrule
$(\alpha,\beta,T)$ & CRA parameters & $(5.0,0.5,0.1)$ \\
\bottomrule
\end{tabularx}
\end{table}

\noindent \textbf{Masking and Unmasking.}
Following Fig.~\ref{fig:radar_protocol}, the Shuffler relays clients' end-to-end key-agreement transcripts to $\mathcal{KC}$ in one uniformly shuffled batch, stripping network and authentication metadata. Clients use $\operatorname{Encode}(\mathbf w_i^t)=\lfloor2^{prec}\mathbf w_i^t\rfloor$ and $\operatorname{Decode}(v)=\operatorname{center}_p(v)/2^{prec}$. The context $x_i^t=(\tau_t,\rho_i)$ uses the public tag $\tau_t=(\texttt{proto},\sigma,t,d,p)$ with session identifier $\sigma$ and canonical length-prefixed serialization $\operatorname{enc}(\cdot)$. Following SecAgg~\cite{bonawitz_practical_2017}, we instantiate masking with HKDF-SHA256~\cite{rfc5869} and AES-CTR~\cite{nist_sp800_38a}:
\begin{equation}
\begin{aligned}
\mathsf{PRK}_i
  &=\operatorname{HKDF\text{-}Extract}
    (\operatorname{enc}(\sigma),K_i),\\
K_{i,t}^{\mathrm{mask}}\parallel I_{i,t}^{\mathrm{mask}}
  &=\operatorname{HKDF\text{-}Expand}
    (\mathsf{PRK}_i,\operatorname{enc}(x_i^t),32).
\end{aligned}
\label{eq:concrete_prf_derivation}
\end{equation}
The output supplies a 16-byte AES key and a 16-byte initial counter; the $8d$-byte keystream is parsed into little-endian 64-bit words $q_{i,\ell}^t$, and
\begin{equation}
\mathsf{PRF}(K_i,x_i^t)_\ell
= q_{i,\ell}^t \bmod 2^{63},
\qquad 0\le \ell<d.
\label{eq:concrete_prf_mask}
\end{equation}
Taking the low $63$ bits avoids reduction bias in $\mathbb Z_{2^{63}}$, modular inner products use overflow-safe arithmetic (e.g., 128-bit intermediates), and distinct contexts derive fresh key--counter pairs, preventing keystream reuse. $\mathcal{KC}$ enforces the checks of Section~\ref{sec:mask_protocol} with a consumed flag per server, session, and round, so each round releases at most one set of disjoint aggregates over at least $k_{\min}$ members. $\mathcal{KC}$ cannot attest that this partition comes from iDBHC; this provenance falls under the honest-but-curious server assumption.

\noindent\textbf{LSH Proxy Construction.}
From the fresh post-submission seed $\xi_t$, $\mathcal S$ and $\mathcal{KC}$ derive independent Gaussian vectors $\mathbf a_k^t\sim\mathcal N(0,I_d)$ and offsets $b_k^t\sim\mathrm{Uniform}[0,w]$ (Table~\ref{tab:crypto_parameters}). Under the no-wrap condition below, Lemma~\ref{lem:lsh_projection_recovery} recovers signed projections $z_{j,k}^t$; the server rescales $\widetilde z_{j,k}^t=z_{j,k}^t/(2^{prec}s_a)$ and constructs
\begin{equation}
\begin{aligned}
h_{j,k}^t
&=\left\lfloor\frac{\widetilde z_{j,k}^t+b_k^t}{w}\right\rfloor,
\qquad
H_j^t=(h_{j,1}^t,\ldots,h_{j,K}^t),\\
D_{j\ell}^t
&=w\,\frac{\operatorname{Hamming}(H_j^t,H_\ell^t)}{K}.
\end{aligned}
\end{equation}
\phantomsection\label{sec:lsh_proxy_calibration}
We calibrate the proxy, including encoding, projection quantization, and finite-$K$ effects, against exact $\ell_2$ results in six MNIST runs (IID and $\alpha_{\mathrm{Dir}}=0.8$; $20\%$ ALIE, GN, or LF attackers). Over the final 10 rounds, proxy distances attain mean Spearman/Pearson correlations of $0.988/0.987$, and iDBHC partitions attain mean normalized mutual information (NMI) of $0.878$; Table~\ref{tab:lsh_proxy_calibration} reports the full results.

\begin{table}[htbp]
\centering
\scriptsize
\setlength{\tabcolsep}{3pt}
\caption{LSH Proxy Fidelity Diagnostics Under MNIST.}
\label{tab:lsh_proxy_calibration}
\begin{tabular*}{\columnwidth}{@{\extracolsep{\fill}}llcllll@{}}
\toprule
\textbf{Split} & \textbf{Attack} & \textbf{Acc.} & \textbf{MRW}$\boldsymbol{\downarrow}$ & \textbf{Spearman}$\boldsymbol{\uparrow}$ & \textbf{Pearson}$\boldsymbol{\uparrow}$ & \textbf{NMI}$\boldsymbol{\uparrow}$ \\
\midrule
Non-IID & ALIE & 98.85 & 0.017 & 0.992 & 0.995 & 0.944 \\
Non-IID & GN & 98.70 & 0.021 & 0.990 & 0.987 & 0.784 \\
Non-IID & LF & 98.76 & 0.014 & 0.991 & 0.965 & 0.951 \\
IID & ALIE & 99.01 & 0.009 & 0.987 & 0.997 & 0.918 \\
IID & GN & 98.90 & 0.016 & 0.990 & 0.988 & 0.780 \\
IID & LF & 98.97 & 0.008 & 0.976 & 0.992 & 0.893 \\
\bottomrule
\end{tabular*}

\end{table}

\noindent\textbf{Encoding Correctness and No-Wrap Conditions.}
\emph{Update bound.} For an honest client, the transmitted delta $\mathbf w_i^t=\boldsymbol\theta_t-\boldsymbol\theta_i^t$ omits the $\eta S$ normalization of the convergence analysis. With constant learning rate $\eta$, no weight decay, momentum $\nu\in[0,1)$ reset at each local training call, and minibatch gradients clipped to norm $G$, $E$ epochs with batch size $n_{\mathrm{bs}}$ over $n_{\mathrm{total}}$ non-root samples permit at most $S_{\max}:=E\lceil n_{\mathrm{total}}/n_{\mathrm{bs}}\rceil$ local steps under any partition, so
\begin{equation}
\|\mathbf w_i^t\|_2\le U:=\eta G\,
\frac{S_{\max}-(S_{\max}+1)\nu+\nu^{S_{\max}+1}}{(1-\nu)^2}.
\label{eq:update_bound_momentum}
\end{equation}

\noindent\emph{Aggregation.} Floor encoding gives $B_{\mathrm{enc}}\le 2^{prec}U+1$, so every honest cluster decodes without wraparound if $N(2^{prec}U+1)<p/2$. Centered representatives satisfy $\widehat{\mathbf w}_i^t=\operatorname{Encode}(\mathbf w_i^t)\in\mathbb Z^d$ and $\|\widehat{\mathbf w}_i^t\|_2\le 2^{prec}U+\sqrt d$; the privacy theorem treats decoded centroids as exact rationals determined by encoded sums and cluster sizes.

\noindent\emph{Projection.} No wraparound occurs if $\bigl|\langle\widehat{\mathbf w}_i^t,\bar{\mathbf a}_k^t\rangle\bigr|<p/2$. Because updates are fixed before the Gaussian vectors are drawn, $\langle\widehat{\mathbf w}_i^t,s_a\mathbf a_k^t\rangle\sim\mathcal N(0,s_a^2\|\widehat{\mathbf w}_i^t\|_2^2)$, and coefficient rounding adds at most $\|\widehat{\mathbf w}_i^t\|_1/2\le\sqrt d\,\|\widehat{\mathbf w}_i^t\|_2/2$. A Gaussian tail bound and a union bound over $NKR$ projections give simultaneous no-wrap with probability at least $1-\delta$ if
\begin{equation}
\frac p2\ge
\bigl(2^{prec}U+\sqrt d\bigr)
\left(\frac{\sqrt d}{2}
+s_a\sqrt{2\ln\frac{2NKR}{\delta}}\right).
\label{eq:projection_no_wrap_parameters}
\end{equation}
All experimental settings satisfy both conditions with $\delta=2^{-128}$. Byzantine clients may submit arbitrary residues in $\mathbb Z_p^d$, so wraparound gives them no additional capability; iDBHC and CRA handle their influence.

\subsection{Experiment Setup}
\label{sec:exp_setting}

\begin{table}[t]
\centering
\scriptsize
\setlength{\tabcolsep}{2pt}
\caption{Datasets and Model Settings}
\label{tab:datasets_models}
\begin{tabular*}{\columnwidth}{@{\extracolsep{\fill}}l l c c c@{}}
\toprule
\textbf{Dataset} & \textbf{Model} & \textbf{\# Parameters} & \textbf{\# Rounds} & \textbf{Learning Rate} \\
\midrule
MNIST & CNN & 21,840 & $100$ & $0.1$ \\
CIFAR-10 & CNN & 537,610 & $300$ & $0.01$ \\
Fashion-MNIST & MLP & 535,818 & $50$ & $0.1$ \\
EMNIST ByClass & LeNet & 66,126 & $50$ & $0.1$ \\
\bottomrule
\end{tabular*}
\end{table}

\noindent \textbf{Attacks.}
We use attacker fractions $P_m \in \{0.1,0.2,0.3,0.4,0.5\}$. LF~\cite{bhagoji2019analyzing} uses $y\leftarrow C-1-y$ ($C$ classes); GN~\cite{blanchard_machine_2017} uses Gaussian noise with standard deviation $0.5$. ALIE~\cite{baruch_little_2019} uses $z_{\max}=2$, and IPM~\cite{xie_fall_2020} uses $\epsilon=1.0$. Min-Max~\cite{shejwalkar_manipulating_2021} uses $\lambda_{\max}=40$ and direction $-\boldsymbol\mu/\|\boldsymbol\mu\|_2$, where $\boldsymbol\mu$ is the benign update mean.

\noindent \textbf{Baselines.}
We exclude DSFL, whose cross-round credit tracking and client exclusion~\cite{herath_dsfl_2025} fall outside our fixed-participation setting, and LSHFed~\cite{cheng_lshfed_2026}, whose public implementation lacked components needed to reproduce the complete protocol at the time of evaluation. FLTrust, PriRoAgg, ESFL, HPE-LSH, and ClusterGuard are compared on MNIST and CIFAR-10, and all but FLTrust also on Fashion-MNIST and EMNIST. FLTrust uses the same $100$-sample root dataset as \tool, and ESFL uses KMeans with $2$ clusters. ClusterGuard uses VRF-based cluster size $4$, $\rho_{\mathrm{CG}}=3$, $bl_1=1.5$, $bl_2=0.05$, and $100$ root samples, or $500$ on EMNIST (Appendix~\ref{sec:generalizability}).

\subsection{Supplementary Evaluation}
\label{sec:supplementary_evaluation}

\noindent\textbf{Additional results for RQ1 and RQ2.}%
\phantomsection\label{sec:rq1-mnist}\label{sec:non_iid_robust}
The repository provides \href{https://anonymous.4open.science/r/RADAR-3610/radar_appendix/Figures/MNIST_accuracy_curves.pdf}{MNIST accuracy curves} with $20\%$ attackers under IID and Non-IID data (RQ1) and \href{https://anonymous.4open.science/r/RADAR-3610/radar_appendix/Figures/Non_iid_accuracy.pdf}{GN, IPM, and ALIE results} under extreme Non-IID data (RQ2), where \tool achieves higher final accuracy than ESFL and ClusterGuard, e.g., around $70\%$ versus below $20\%$ under ALIE on CIFAR-10 with $30\%$ attackers at $\alpha_{\mathrm{Dir}}=0.1$.

\noindent\textbf{Hyperparameter sensitivity.}%
\phantomsection\label{sec:sensitivity_para}
\label{subsec:eval_sensitivity}
On CIFAR-10 with $P_m = 30\%$, we report accuracy for CRA parameters under ALIE and Min-Max with IID and Non-IID ($\alpha_{\mathrm{Dir}}=0.8$) data, and for LSH parameters under LF and GN.

\noindent\emph{CRA parameters $(\alpha,\beta)$.}
Over $\alpha \in \{1,2,5,10\}$ and $\beta \in \{0.1,0.2,0.5,1.0\}$, the sensitivity table in the anonymous repository shows accuracy spans of $1.28$ and $0.58$ points under IID data, and $1.39$ and $1.88$ points under Non-IID data, so moderate settings, $\alpha\in[2,10]$ and $\beta\in[0.2,0.5]$, form a robust default range.

\noindent\emph{LSH parameters $(K,w)$.}
Over five values each of $K$ ($256$--$4{,}096$) and $w$ ($1$--$20$), the \href{https://anonymous.4open.science/r/RADAR-3610/radar_appendix/Figures/LSH_k_w_sensitivity_heatmap.pdf}{sensitivity heatmaps} show that $w=5\text{--}10$ and $K\ge 1{,}024$ generally give the highest accuracy; we therefore use the CIFAR-10 settings in Table~\ref{tab:crypto_parameters} to balance robustness and communication cost.

\noindent\textbf{Generalizability.}%
\phantomsection\label{sec:generalizability}
To test cross-dataset and cross-architecture transfer, we evaluate \tool on Fashion-MNIST~\cite{xiao2017fashion} with an MLP~\cite{taud2017multilayer} and EMNIST ByClass~\cite{cohen2017emnist} with a LeNet-style CNN~\cite{lecun_gradient-based_1998} under IID and Non-IID partitions ($\alpha_{\mathrm{Dir}}\in\{0.8,0.4,0.1\}$), with LF, GN, ALIE, IPM, and Min-Max at $10\%$--$50\%$ attackers, against ESFL, PriRoAgg, ClusterGuard, and HPE-LSH. The anonymous repository provides the complete accuracy table. It also includes accuracy-versus-attacker-ratio plots for Fashion-MNIST under LF and GN and EMNIST under IPM and Min-Max. Because EMNIST has 62 classes, ClusterGuard uses 500 root samples to reduce benign-class filtering, while \tool retains its default 100. With $50\%$ IID IPM attackers, \tool achieves $87.78\%$ on Fashion-MNIST and $84.37\%$ on EMNIST, versus at most $78.06\%$ and $76.99\%$ for the baselines (both ESFL), and across the IID and $\alpha_{\mathrm{Dir}}=0.8$ settings it stays within $84.92\%$--$88.20\%$ and $83.32\%$--$85.09\%$, respectively, indicating that its robustness transfers across datasets and architectures.

\end{document}